\documentclass[aps,letterpaper,twocolumn,preprintnumbers,floatfix,superscriptaddress,nofootinbib]{revtex4-1}

\usepackage{amsmath}
\usepackage{amsfonts}
\usepackage{amssymb}
\usepackage{graphicx, rotating}
\usepackage{latexsym}
\usepackage{color}
\usepackage[dvipsnames]{xcolor}
\usepackage{multirow}
\usepackage{xfrac}
\usepackage{empheq}

\usepackage{xcolor,colortbl}

\usepackage{slashed}
\usepackage{hyperref}
\hypersetup{colorlinks, citecolor=bluscuro, linkcolor=bluscuro, urlcolor=bluscuro}
\definecolor{rossos}{cmyk}{0,1,1,0.55}
\definecolor{bluscuro}{rgb}{0.15, 0.2, .85}
\definecolor{bluchiaro}{cmyk}{1,.3,0.,0.1}
\definecolor{verdescuro}{rgb}{0.3,0.8,0.3}

\newcommand{\nn}{\nonumber}

\newcommand{\be}{\begin{equation}}
\newcommand{\ee}{\end{equation}}
\newcommand{\bea}{\begin{eqnarray}}
\newcommand{\eea}{\end{eqnarray}}

\def\Re{{\rm Re\,}}
\def\Im{{\rm Im\,}}
  
 \def\Disc{\mathrm{Disc}\,}

\begin{document}
\preprint{QMUL-PH-25-06}
\widetext

\title{Bootstrapping the Froissart bound at Finite Energy}

\author{Miguel Correia}
\affiliation{Department of Physics, McGill University, 3600 Rue University, Montr\'eal, H3A 2T8, QC Canada}
\author{Alessandro Georgoudis}
\affiliation{Centre for Theoretical Physics, Department of Physics and Astronomy,
Queen Mary University of London, Mile End Road, London E1 4NS, United Kingdom}
\author{Andrea L. Guerrieri}
\affiliation{CERN, Theoretical Physics Department, CH-1211 Geneva 23, Switzerland}
\affiliation{Department of Mathematics, City St. George's, University of London, \\Northampton Square, EC1V 0HB, London, UK}

\begin{abstract}

\noindent The Froissart--Martin bound has long provided the only universal constraint on the high-energy growth of total cross-sections, but its asymptotic nature has limited its use at collider energies. We use the nonperturbative S-matrix bootstrap to derive a universal finite-energy bound on an averaged total cross-section. The bound reproduces Froissart growth at high energy and determines subleading corrections: the leading correction is universal, while the first theory-dependent term is controlled by low-energy S-matrix data that can itself be bounded by the bootstrap. Comparing the finite-energy bound with proton--proton data shows that TeV-scale scattering remains far from the asymptotic {Froissart} regime. The extremal bootstrap amplitude further displays qualitative signatures of soft hadronic scattering, including a rising total cross-section, diffractive-cone shrinkage, diffractive minima, and towers of higher-spin resonances. Our results provide a finite-energy, first-principles framework for forward hadronic scattering.

\end{abstract}

\maketitle
\medskip

\section*{Introduction}

\begin{figure}
    \centering
    \includegraphics[width=0.95\linewidth]{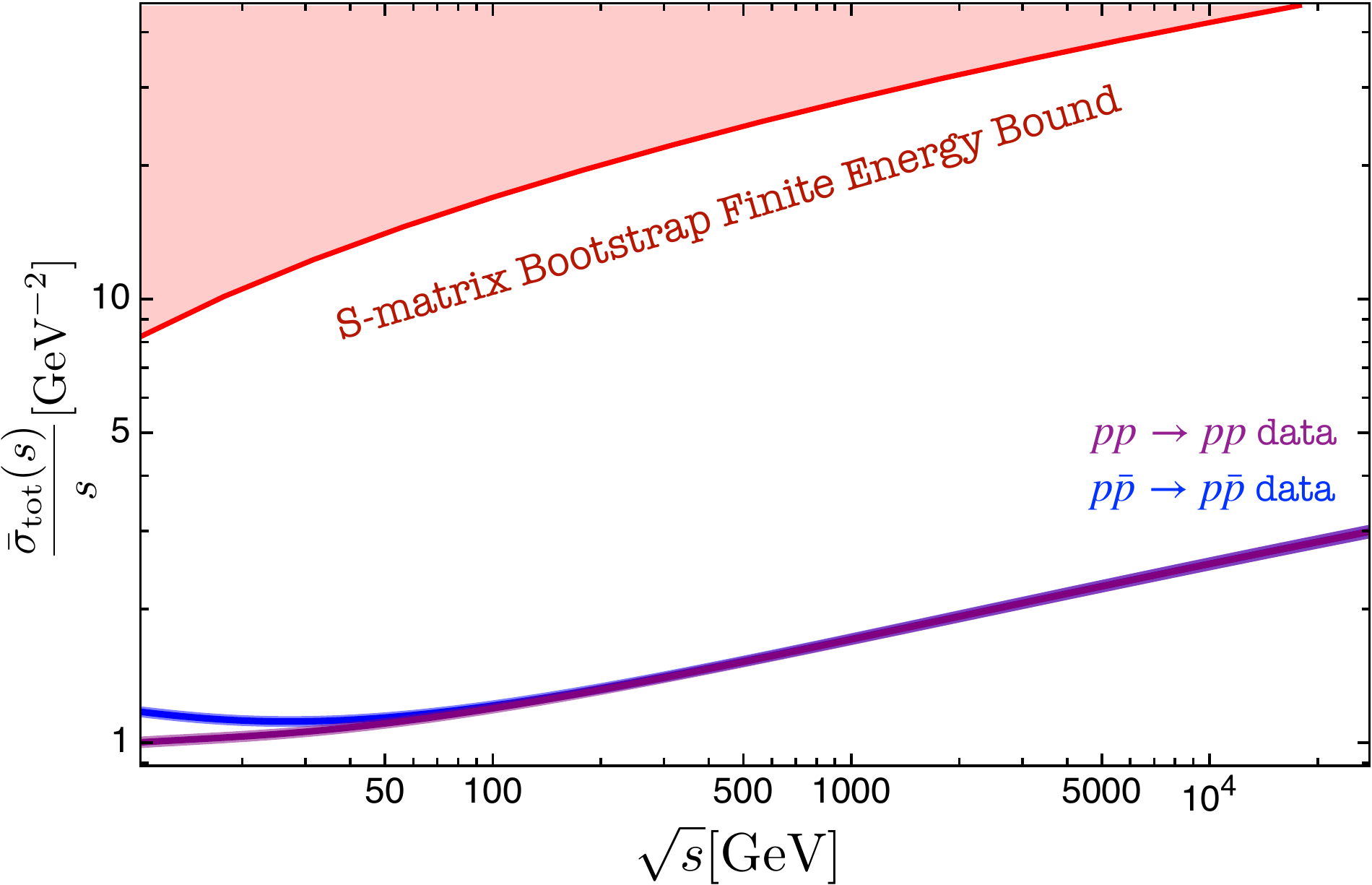}
   \caption{{The red excluded region corresponds to the universal bound derived here for the integrated cross-section \eqref{eq:integrated_cross_section} for identical-scalar scattering, shown in units with $m=1\,\mathrm{GeV}$ chosen as a characteristic hadronic scale in this regime \cite{ANSELM1972487}. We also show a nominal comparison with experimental $pp$ and $p\bar p$ data, plotted in purple and blue, respectively, using the phenomenological fits of Ref.~\cite{ParticleDataGroup:2024cfk}.}}
    \label{fig:LHC_vs_us}
\end{figure}

The total cross-section is one of the most basic observables in nature: it measures the probability that two particles interact. Yet, in quantum chromodynamics (QCD), its behaviour at high energies remains beyond first-principles understanding. Measurements of proton–proton collisions, culminating at the Large Hadron Collider (LHC) at a centre-of-mass energy of 13.6~TeV, show that the total cross-section rises slowly but persistently with energy \cite{ParticleDataGroup:2024cfk} (Fig.~\ref{fig:LHC_vs_us}). Despite more than six decades of experimental study and extensive phenomenological modelling, there is no model-independent prediction that can be directly confronted with these data at finite energy.

A further subtlety is that the total cross-section is defined through the forward limit of the scattering amplitude.
Pointwise bounds at fixed energy can therefore be sensitive to narrow resonances and threshold effects. A robust finite-energy statement instead requires an averaged, or integrated, cross-section.
As we show below, this can be implemented in a controlled way and plays a crucial role in obtaining rigorous bounds.

In this Letter we address this problem using the modern numerical S-matrix bootstrap \cite{Paulos:2016but,Paulos:2017fhb,Homrich:2019cbt}. Imposing only the general principles of quantum mechanics, relativity and analyticity, we derive a universal upper bound on the averaged total cross-section for scalar particles at finite energy. We then compare the scale of this bound with proton--proton measurements, using collider data as a physical benchmark (red exclusion region in Fig.~\ref{fig:LHC_vs_us}). This yields a first-principles exclusion curve at collider-scale energies and shows that rigorous S-matrix bounds can be numerically relevant far from the asymptotic regime.

The underlying difficulty is the severe separation of scales in forward QCD.
The total cross-section is controlled by scattering at small momentum transfer, of order \(\Lambda_{\rm QCD}\), even when the centre-of-mass energy is many orders of magnitude larger.
The process is therefore both high-energy and non-perturbative: quarks and gluons are confined into hadrons, but the large collision energy places the observable beyond the reach of existing non-perturbative methods, including lattice QCD and effective field theories.
Forward scattering at collider energies thus probes a regime where first-principles control is simultaneously most needed and least available \cite{Gross:2022hyw}.

This problem was one of the original motivations for the S-matrix bootstrap programme of the 1960s \cite{chew1966analytic}, whose most celebrated result is the Froissart–Martin bound \cite{Froissart:1961ux,Martin:1965jj},
\begin{equation}
\label{eq:Froissart}
\sigma_\text{tot}(s\to\infty)\leq \frac{4\pi}{{t_\text{gap}}}\log^2{\frac{s}{s_0}},
\end{equation}
where ${t_\text{gap}} > 0$ is set by the mass gap in the crossed channel, and $s_0$ is a reference scale. However, this bound applies only in the strict asymptotic limit and cannot be directly confronted with experimental data.\footnote{Finite-energy bounds on averaged total cross-sections in terms of low-energy crossed-channel data were obtained by Yndurain, Martin and Roy~\cite{Yndurain:1972ix,Martin:2014}; related inelastic bounds were derived in~\cite{Martin:2015}. Here the low-energy input is bounded nonperturbatively using the S-matrix bootstrap.}

We show that the modern bootstrap allows one to go beyond this limitation, determining subleading corrections that remain sizeable even at LHC energies (Fig.~\ref{fig:corr_froissart}). Remarkably,
these corrections are controlled by a low-energy constant, such as a second derivative of the amplitude at fixed momentum transfer, whose allowed range can itself be bounded within the bootstrap framework.
This reveals that the high-energy growth of total cross-sections is tied to low-energy hadronic physics, and demonstrates that current collider energies are still far from the asymptotic regime.

Beyond deriving rigorous bounds, we also construct explicit bootstrap amplitudes with growing total cross-sections. Remarkably, without imposing any QCD-specific dynamical input, these amplitudes already capture several qualitative features of high-energy hadronic scattering, including the shrinkage of the diffractive cone, diffractive minima, and Regge-like trajectories populated by higher-spin resonances at lower energies. Our results point towards a first-principles S-matrix approach to forward hadronic scattering in the collider regime.

\section*{Finite-energy bound from causality and unitarity}
\label{sec:anbound}

We derive a universal upper bound on an averaged total cross-section at finite centre-of-mass energy $\sqrt{s}$.
Two ingredients are essential for this construction.

First, the total cross-section is obtained from the forward limit of the scattering amplitude. As a boundary value of an analytic function, the forward amplitude need not admit useful pointwise bounds at fixed energy.

For concreteness, we consider scattering of identical scalar particles of mass $m=1$, in which case
\begin{equation}
\sigma_{\rm tot}(s)=\frac{\Im T(s,0)}{\sqrt{s(s-4)}}.
\end{equation}
Its value at fixed energy need not be bounded: as we show explicitly in Supplemental Material~\cite{SupplementalMaterial}, Sec.~I, consistent amplitudes can be constructed for which $\sigma_{\rm tot}(s)$ becomes arbitrarily large at isolated energies.%

More generally, one may introduce smeared observables of the form
\begin{equation}
\bar{\sigma}_{\rm tot}[\phi]=\int_4^\infty ds'\,\phi(s')\,\sigma_{\rm tot}(s'),
\end{equation}
where \(\phi\) is a positive smearing kernel with compact support.
The methods developed in this work allow us to bound $\bar{\sigma}_{\rm tot}[\phi]$ for a broad class of such kernels -- see Supplemental Material~\cite{SupplementalMaterial}, Sec.~II.

Second, the angular-momentum expansion naturally separates into two regimes with distinct physical origin.
Low angular momenta are directly constrained by unitarity, while the large-$\ell$ tail probes the finite range of interactions and can be related to low-energy data.
This reduces the problem of bounding the smeared cross-section to constraining a single low-energy coefficient.

A particularly convenient choice, proposed by Yndurain~\cite{Yndurain:1972ix}, defines the integrated cross-section
\begin{equation}
\bar{\sigma}_{\rm tot}(s)=\frac{1}{16\pi}\int_{4}^{s} ds'\,\frac{s'-4}{s-4}\,\sigma_{\rm tot}(s').
\label{eq:integrated_cross_section}
\end{equation}
This observable smooths the threshold singularity and admits a direct analytic bound at finite energy, while reducing to the Froissart bound in the asymptotic limit.

\vspace{0.5em}

We now implement this strategy. We consider $2\to2$ scattering of identical scalar particles and denote by $T(s,t)$ the amplitude. Introducing partial waves,
\begin{equation}
S_\ell(s)=1+i\,\frac{\sqrt{s-4}}{32\pi\sqrt{s}}\int_{-1}^{1} dz\,P_\ell(z)\,T\bigl(s,t(z)\bigr),
\end{equation}
where \(t(z)=-(s-4)(1-z)/2\), unitarity implies
\begin{equation}
|S_\ell(s)|^2\leq 1,\qquad s\geq4.
\end{equation}
The optical theorem then gives
\begin{equation}
\sigma_{\rm tot}(s)=\frac{16\pi}{s-4}\sum_{\ell=0}^{\infty}(2\ell+1)\bigl(1-\Re S_\ell(s)\bigr).
\label{eq:cross_section}
\end{equation}
For identical scalars, Bose symmetry implies that only even $\ell$ contribute.
Splitting the angular-momentum sum at some even {integer} $L$ yields
\begin{equation}
\label{eq:ineqint}
\bar{\sigma}_{\rm tot}(s)\leq L(L-1)+\int_{4}^{s} ds'\,\sum_{\ell\geq L}(2\ell+1)\frac{1-\Re S_\ell(s')}{s-4},
\end{equation}
where the low-spin contribution is bounded by unitarity.

The high-spin tail is suppressed by the finite range of interactions implied by the mass gap.
This suppression can be related to a low-energy property of the amplitude.
Defining the low-energy constant at fixed positive momentum $t_0<4$
\begin{equation}
32\pi\,c_2(t_0)=\frac{1}{4}\left.\frac{\partial^2}{\partial s^2}T(s,t_0)\right|_{s=2-\tfrac{t_0}{2}},
\end{equation}
and  {taking the polynomial bound} %
 { $T(s \to \infty,t_0) < s^2$ \cite{Froissart:1961ux,martinbound}} together with crossing symmetry, one obtains the dispersion relation
\begin{equation}
32\pi\,c_2(t_0)=\frac{1}{\pi}\int_{4}^{\infty} ds^\prime\,\frac{\Im T(s^\prime,t_0)}{(s^\prime-2+\tfrac{t_0}{2})^3}\geq0,
\end{equation}
{As we show explicitly in Supplemental Material~\cite{SupplementalMaterial}, expanding $T(s',t_0)$ in partial-waves and} using positivity and monotonicity {of the Legendre polynomial}, the {$\ell \geq L$} contribution {in Eq. \eqref{eq:ineqint} is bounded in terms of} $c_2(t_0)$, yielding {the cross-section bound} %
\begin{equation}
\label{eq:sigmatotanalytic}
{\bar{\sigma}_{\rm tot}(s)
\leq
L(L-1)
+
\frac{2 \pi\,c_{2}(t_0)}{\mathcal{K}_L(s,t_0)}}
\end{equation}
where
\begin{equation}
\mathcal{K}_L(s,t_0)
=
P_L\!\left(1+\frac{2t_0}{s-4}\right)
\frac{\sqrt{s(s-4)}}{(s-2+\tfrac{t_0}{2})^3}.
\end{equation}
 This bound is valid for any even {integer} $L$ and any $t_0\in(0,4)$.
It  can {further} be optimized over $L$, and $t_0$ once the function $c_2(t_0)$ is specified.
Remarkably, the {finite-energy bound on the} total cross-section is controlled by a single low-energy observable.

In the limit $s \to \infty$, the minimization over $L$ can be performed analytically {\cite{Froissart:1961ux, martinbound} (see Supplemental Material~\cite{SupplementalMaterial})}. At fixed $t_0$ one finds
\begin{equation}
L_{\rm optimal} \simeq \sqrt{\frac{s}{4t_0}}\,\log s,
\end{equation}
which reproduces the leading Froissart growth \eqref{eq:Froissart}.

The same saddle also determines the first subleading corrections.
For a theory in which $c_2(t_0)$ remains finite as $t_0\to4$, the optimum is obtained by setting $t_0=4$, giving (see Supplemental Material~\cite{SupplementalMaterial}, Sec. III for the details)
\begin{equation}
\label{eq:Froissartcorr}
\resizebox{\linewidth}{!}{$\displaystyle
\begin{aligned}
\frac{16\pi \bar{\sigma}_{\rm tot}}{s}
\leq
\pi
\Big[
&
\underbrace{\log^2 s}_{\text{Froissart}}
-
\underbrace{\log s\,\log\log s}_{\text{universal}}
\\
&\text{$+$}
\underbrace{2\left(1+\log\!\bigl(16\pi \sqrt{2\pi}c_2(4)\bigr)\right)\log s}_{\text{low-energy input}}
+\cdots\Big].
\end{aligned}
$}
\end{equation}
The leading term is the Froissart contribution, the $-\log s\,\log\log s$ correction is universal, and the first non-universal correction is controlled by the low-energy constant $c_2(4)$.

To obtain instead an absolute theory-independent bound in the scalar bootstrap problem, we remove the remaining low-energy input by maximizing $c_2(t_0)$ over the space $\mathcal A$ of unitary, crossing-symmetric and analytic scalar amplitudes. This gives the rigorous min--max relaxation
\begin{equation}
\boxed{
\max_{\mathcal{A}} \bar{\sigma}_{\rm tot}(s)
\leq
\min_{L,t_0}
\left[
L(L-1)
+
\frac{2\pi\,\max_{\mathcal{A}} c_2(t_0)}{\mathcal{K}_L(s,t_0)}
\right].
\label{eq:finite_energy_bound}
}
\end{equation}
The quantity $\max_{\mathcal A} c_2(t_0)$ is  {rigorously bounded} using the S-matrix bootstrap in the next section {(see Figure \ref{fig:max_c2})}.\footnote{{In fact, we make two different analyticity assumptions for the space $\mathcal{A}$. In the dual approach, we assume only rigorous analyticity properties as in \cite{Guerrieri:2021tak}, while in the primal formulation we assume maximal analyticity.}}

 \section*{Numerical S-matrix bootstrap}
\label{sec:numerical_s_matrix_bootstrap}

\noindent We now determine the maximal value of the low-energy coefficient $c_2(t_0)$ compatible with unitarity, analyticity and crossing symmetry. This quantity provides the only remaining input entering the finite-energy bound derived in the previous section.

To this end, we employ the numerical S-matrix bootstrap following \cite{Guerrieri:2024jkn,EliasMiro:2022xaa,Paulos:2017fhb}. We parameterize the nonperturbative $2\to2$ scattering amplitude using a multi-foliation ansatz
\begin{equation}
T(s,t)=\sum_{q\in Q}\mathcal{F}^N_q(s,t),
\end{equation}
with
\begin{equation}
\label{eq:foliation}
\mathcal{F}^N_q(s,t)=\sum_{a+b\leq N}\alpha_{(a,b)}^{(q)}\left(\rho_s^a \rho_t^b+\rho_s^a \rho_u^b+\rho_t^a\rho_u^b\right),
\end{equation}
where $\rho_s=(\sqrt{p-4}-\sqrt{4-s})/(\sqrt{p-4}+\sqrt{4-s})$ maps the cut $s$-plane to the unit disk. This representation implements crossing symmetry and maximal analyticity by construction.\footnote{The details of our numerical setup are in Supplemental Material~\cite{SupplementalMaterial}, Sec. IV.}

\begin{figure}[!t]
    \centering
\includegraphics[width=0.9\linewidth]{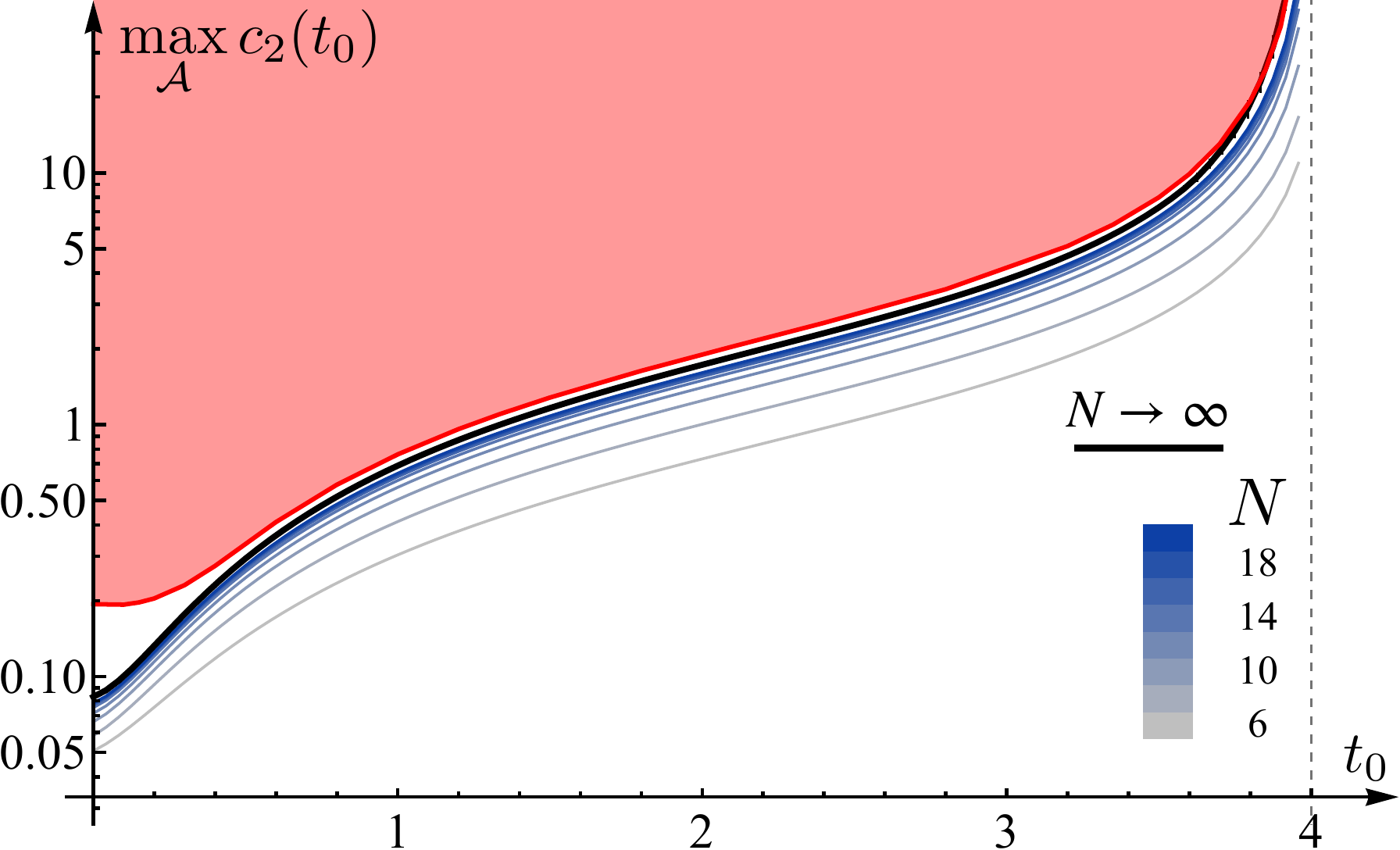}
    \caption{Bootstrap bound on $\max_{\mathcal A} c_2(t_0)$ for $0<t_0<4$. Colours denote different truncation orders $N$, while the black curve is the $N\to\infty$ extrapolation. The endpoint growth is consistent with $c_2(t_0)\sim {A}(4-t_0)^{-1}$ and is naturally interpreted as the emergence of a spin-two threshold state in the extremal scalar amplitude \cite{Correia:2020xtr}. {The red region is rigorously excluded using the dual fixed-$t$ Bootstrap \cite{Guerrieri:2021tak}}.}

    \label{fig:max_c2}
\end{figure}

The coefficients $\alpha^{(q)}_{(a,b)}$ are constrained by unitarity, which we impose numerically on partial waves up to spin $\ell\leq {\ell}_{\rm max}$ via the condition
\begin{equation}
\begin{pmatrix}
1-\Im S_\ell(s) & \Re S_\ell(s) \\
\Re S_\ell(s) & 1+\Im S_\ell(s)
\end{pmatrix}
\succeq 0,
\end{equation}
together with additional positivity constraints for $\ell>{\ell}_{\rm max}$ \cite{EliasMiro:2022xaa,Guerrieri:2022sod}. The resulting optimization problem is solved using \texttt{SDPB} \cite{Landry:2019qug}, and convergence is controlled by increasing the truncation order $N$.

Using this setup, we determine the maximal allowed value of $c_2(t_0)$, shown in Fig.~\ref{fig:max_c2}. We observe that $c_2(t_0)$ grows rapidly as $t_0\to4$, reflecting the increasing sensitivity of the amplitude to low-energy data near threshold.
{In Figure~\ref{fig:max_c2} we also show the red exclusion region obtained using the dual Bootstrap based on axiomatic analyticity assumptions~\cite{Guerrieri:2021tak,Guerrieri:2023qbg,EliasMiro:2026kww}. This bound certifies our primal results and extrapolation.}\footnote{{The details of the numerical dual bound are given in Supplemental Material~\cite{SupplementalMaterial} Sec. IV.}}

Having obtained {a rigorous bound on} $\max_{\mathcal A} c_2(t_0)$, we numerically minimize the finite-energy bound \eqref{eq:sigmatotanalytic} at fixed $s$ to produce the exclusion bound in Fig. \ref{fig:LHC_vs_us}.\footnote{See Supplemental Material~\cite{SupplementalMaterial}, Sec. V (for the large $N$ extrapolation of the Bootstrap bounds) and Sec. VI (for the numerical minimization of \eqref{eq:finite_energy_bound}).} In contrast with the Froissart bound, where $t_0=4$ is optimal, this is no longer the case: the divergence of $c_2(t_0)$ as $t_0\to4$ overwhelms the gain from larger $t_0$. Thus the absolute scalar bootstrap bound probes precisely the regime where the finite-scattering-length assumption used in the classical analysis of \cite{Yndurain:1972ix} breaks down.

\begin{figure}[t]
    \centering
    \includegraphics[width=1.\linewidth]{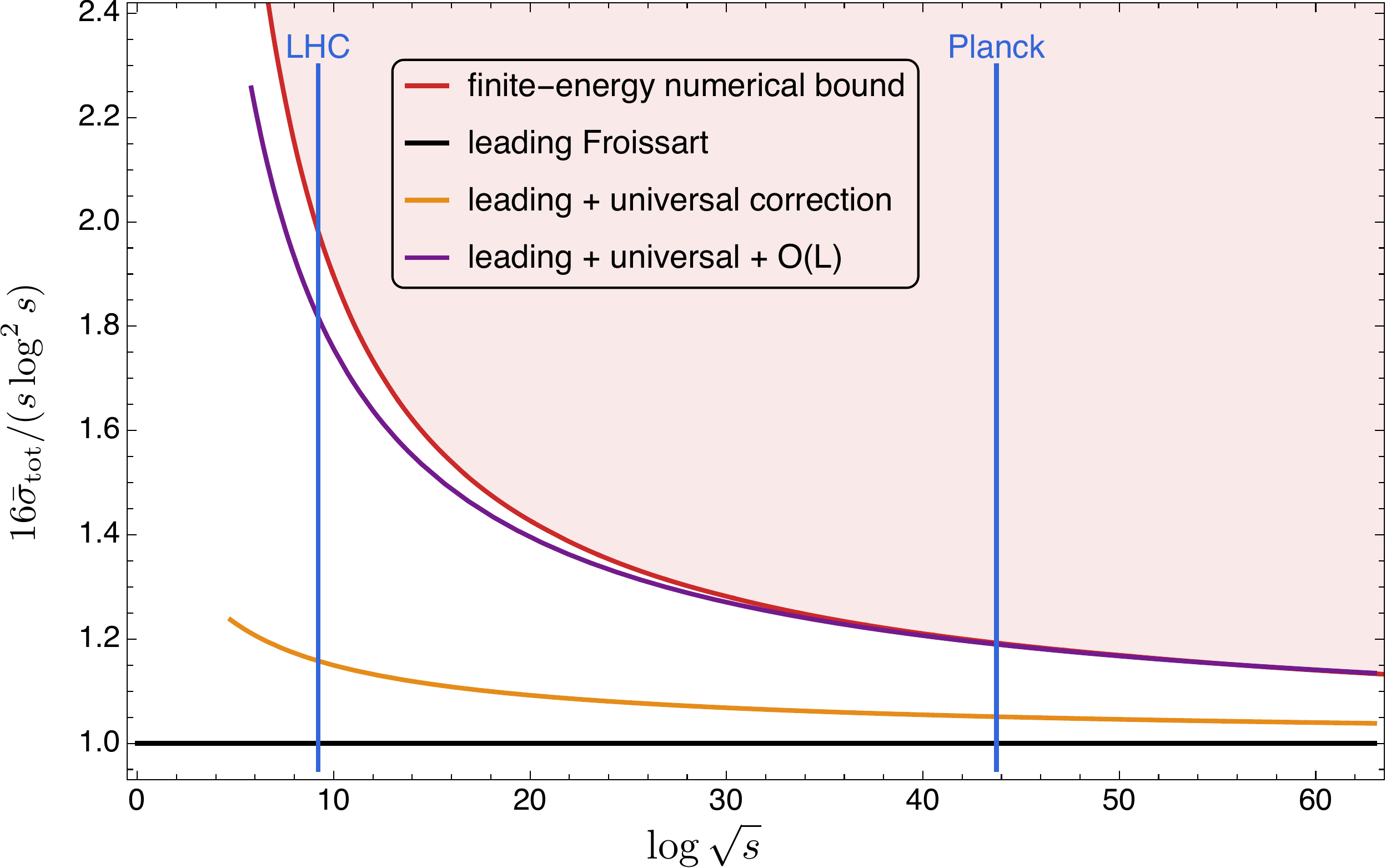}
\caption{
Comparison between the finite-energy numerical bound and its large-\(s\) asymptotic expansion.
We plot \(16\, \bar\sigma_{\text{tot}}(s) /(s\log^2 s)\) as a function of \(x=\log\sqrt{s}\).
The black line is the leading Froissart term, the orange curve includes the \((+\log s \log \log s)\) correction, and the purple curve also includes the \(O(\log s)\) we predict.
The slow convergence shows that finite-energy corrections remain important even at collider and Planckian energies.
}    \label{fig:corr_froissart}
\end{figure}

This divergence is consistent with the extremal amplitude developing a spin-two threshold state.
Assuming that $c_2(t_0)\sim A (4-t_0)^{-p}$ for some positive $p$, this divergence modifies the universal correction to the Froissart bound
\begin{equation}
    \max_{\mathcal{A}} \bar{\sigma}_{\rm tot}(s)
\leq \frac{{s}\log^2 s}{16}\Big[1+(2p-1)\frac{\log\log s}{\log {s}}+\dots\Big]
\label{eq:bound_optimal}
\end{equation}
From the numerical bound \ref{fig:max_c2} we can estimate that $p=1$.
The remaining constant will now depend on the slope $A$ close to $t_0\to 4$.
The modified expression for the asymptotic bound can be found in Supplemental Material~\cite{SupplementalMaterial}, Sec. III, while the complete numerical analysis is in Supplemental Material~\cite{SupplementalMaterial}, Sec. V.

Figure~\ref{fig:corr_froissart} compares the finite-energy numerical bound with its large-$s$ asymptotic approximations. The comparison shows that the subleading corrections remain large even at LHC energies, and in fact remain numerically important up to much higher energies. Therefore, for comparison with collider data, one should use the finite-energy numerical bound rather than the leading Froissart asymptotics.

\section*{Conclusion and Outlook}

We have shown that modern S-matrix bootstrap methods can turn the Froissart--Martin bound into a controlled finite-energy constraint on high-energy scattering. Combining analytic bounds with numerical bootstrap data, we derived a universal finite-energy bound on the averaged total cross-section. The bound depends on a single low-energy dispersive observable, \(c_2(t_0)\), equivalently a second derivative of the amplitude at fixed momentum transfer. In the asymptotic limit it reproduces the Froissart--Martin result \eqref{eq:Froissart}, while at finite energy it contains computable subleading corrections controlled by low-energy S-matrix data; see Eq.~\eqref{eq:Froissartcorr}. These corrections remain large at present collider energies, including at \(\sqrt{s}=13\)~TeV, see Fig.~\ref{fig:corr_froissart}, showing that current hadron-collider data remain far from the asymptotic regime {in which a direct comparison with the Froissart--Martin bound is justified \cite{GRAU201270}.}

The coefficient \(c_2(t_0)\) is a dispersive measure of interaction strength. In particular, at \(t_0=0\) the optical theorem relates it to a positive weighted integral of the total cross-section. The numerical observation that the same amplitude maximizes \(c_2(t_0)\) throughout the range of \(t_0\) therefore suggests that this extremal solution realizes, in an operational sense, the strongest interacting scalar theory compatible with unitarity, crossing symmetry and analyticity.

Within our numerical ansatz \eqref{eq:foliation}, this extremal solution satisfies crossing symmetry and maximal analyticity by construction, and obeys unitarity to the imposed numerical accuracy. Yet, without microscopic QCD input, it displays several distinctive features usually associated with soft hadronic scattering: a rising total cross-section, towers of higher-spin resonances, Regge-like behaviour, a shrinking diffractive cone, and diffractive minima.

\begin{figure}[t]
    \centering
    \includegraphics[width=1\linewidth]{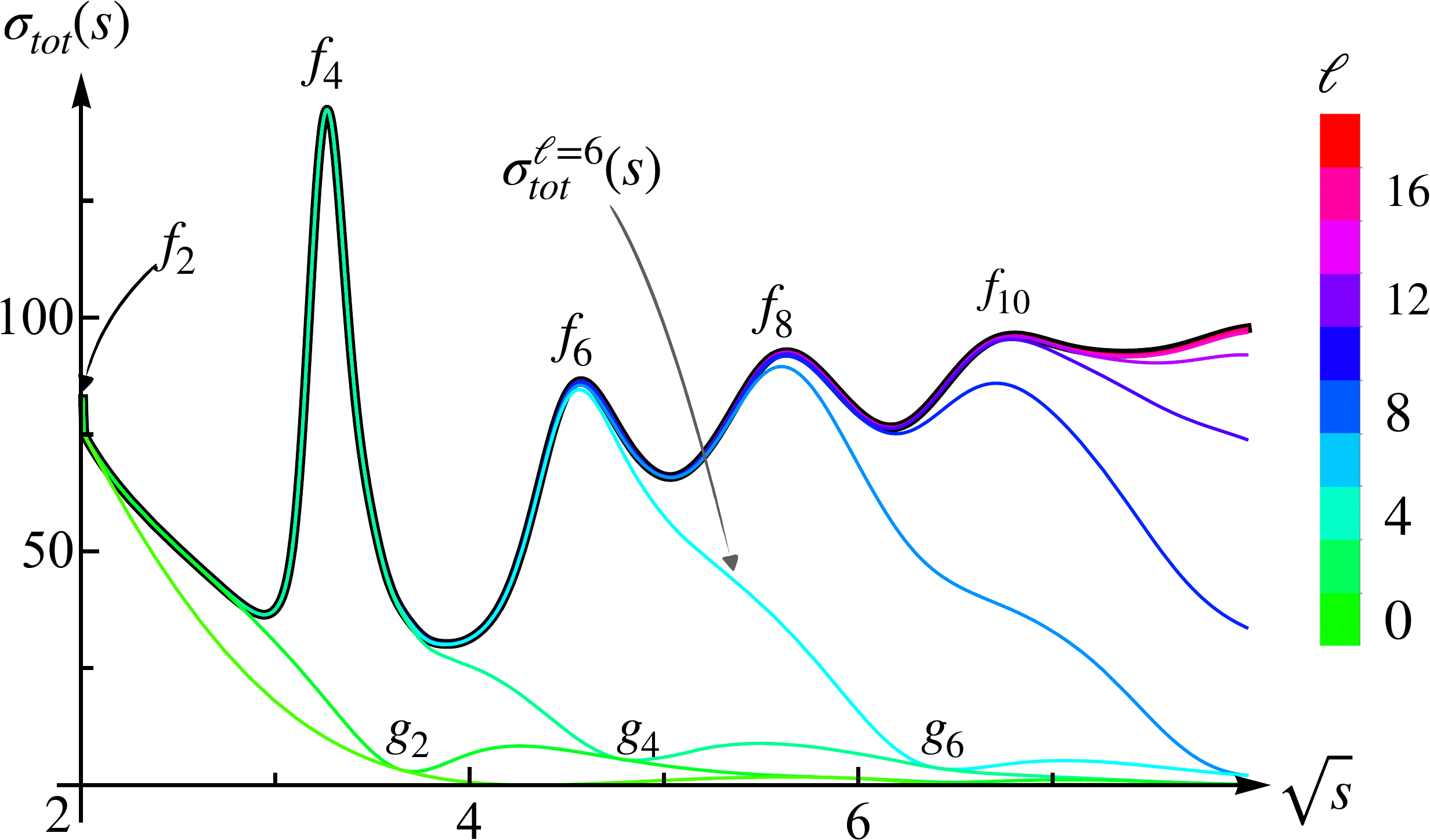}
    \caption{Profile of the total cross-section of the Froissart amplitude for \(N=20\). We show the energy window in which the numerical solution is well converged. Different colours denote the cumulative partial-wave cross-sections, \(\sigma_\text{tot}^{(\ell)}(s){=} \sum_{\ell'=0}^{\ell}\frac{16\pi(2\ell'+1)}{s-4}(1{-}\Re S_{\ell'}(s))\), for different spin cutoffs, highlighting the resonance content. The peaks, denoted by \(f_\ell\), can be identified with resonances lying on the Regge trajectory \(A\) in the \emph{Chew--Frautschi plot} in Supplemental Material~\cite{SupplementalMaterial}, Sec.~VII.
    }
    \label{fig:Froissart_total_sigma}
\end{figure}

This provides a concrete realization of a long-standing idea from the original S-matrix programme: that qualitative features of strong-interaction scattering may be dictated, to a surprising extent, by consistency alone \cite{Chew:1962eu,chew1966analytic,Kupsch:2008hq}. In our construction, the growth of the total cross-section is accompanied by resonances whose spins increase with mass and organize into Regge-like trajectories; see Fig.~\ref{fig:Froissart_total_sigma}. Direct inspection of the pole structure in the complex plane reveals several vacuum trajectories, reminiscent of the Pomeron sector of hadronic scattering (see the \emph{Chew--Frautschi plot} in the Supplemental Material~\cite{SupplementalMaterial}, Sec.~VII). This provides an agnostic bootstrap realization of qualitative structures long expected from Regge theory \cite{Donnachie_Dosch_Landshoff_Nachtmann_2002,Oehme:1971omw,Oehme:1973ch,Pakvasa:1974av,Dubovikov:1976ub,Kupsch:1982aa,Kupsch:2008hq}.

\begin{figure}
    \centering
    \includegraphics[width=0.9\linewidth]{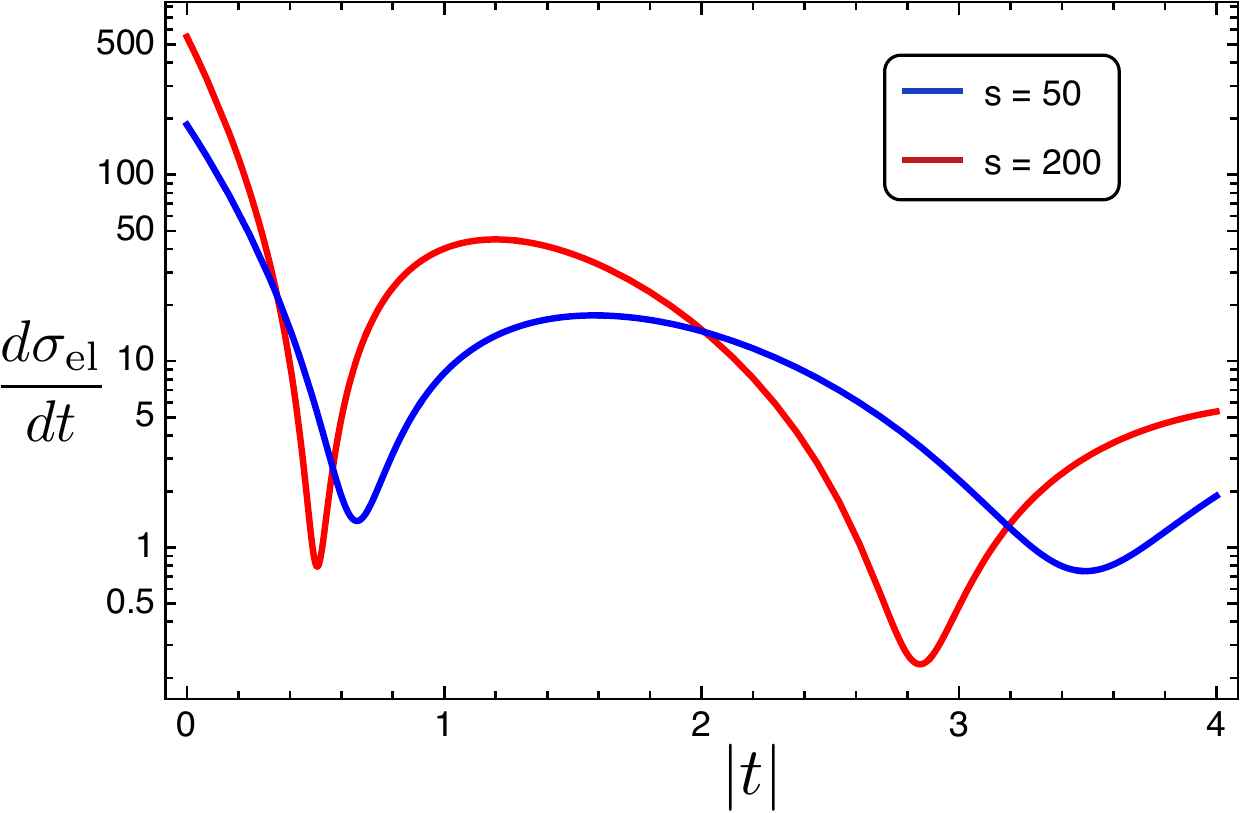}
    \caption{Diffractive cone of the Froissart amplitude. The elastic differential cross-section exhibits an approximately exponential fall-off at small \(|t|\), while at larger \(|t|\) it develops quasi-periodic dips reminiscent of a black-disk diffraction pattern. The forward peak becomes steeper as \(s\) increases, corresponding to shrinkage of the diffractive cone.}
    \label{fig:diffractive_cone}
\end{figure}

The explicit amplitude also gives access to differential observables. In particular, the elastic differential cross-section,
\be
\label{eq:elasticsigma}
\frac{d \sigma_{\rm el}}{dt}
=
\frac{|T(s,t)|^2}{16 \pi s (s-4)} ,
\ee
is shown in Fig.~\ref{fig:diffractive_cone}. It is sharply peaked in the forward direction, falls approximately exponentially at small momentum transfer, and becomes steeper as the energy increases, exhibiting the classic shrinkage of the diffractive cone. At larger momentum transfer, it develops diffractive minima reminiscent of the dip--bump structure seen in proton--proton scattering \cite{ParticleDataGroup:2024cfk}.

{There are, nonetheless, important differences with proton--proton scattering. The extremal bootstrap amplitude has an infinite spin-two scattering length, which is not realized experimentally, although the broad $f_2(1950)$ resonance lies intriguingly close to the $p\bar p$ threshold \cite{ParticleDataGroup:2024cfk}. More generally, our single-scalar setup does not capture the color and gauge structure of QCD, including ordinary meson Regge trajectories \cite{Albert:2022oes,Albert:2023seb} and the Odderon sector distinguishing $pp$ from $p\bar p$ scattering \cite{TOTEM:2018psk}. Phenomenologically, the extremal amplitude develops several diffractive minima rather than the single one currently resolved in $pp$ scattering, suggesting that further minima might emerge at higher energies or momentum transfer \cite{TOTEM:2017asr,TOTEM:2018psk}, and is exactly elastic whereas proton scattering is strongly inelastic \cite{TOTEM:2017asr}. Finally, its cross section rises earlier and more rapidly, whereas in $pp$ scattering the cross section initially decreases until $\sqrt{s}\sim70,\mathrm{GeV}$, conventionally attributed to subleading meson trajectories, before Pomeron exchange dominates \cite{Collins:1977jy,Donnachie_Dosch_Landshoff_Nachtmann_2002}.}

Several improvements are  within reach. The present scalar setup should be extended to external particles with spin, and in particular to fermions, as well as to particles with different masses and internal quantum numbers such as isospin, building on existing bootstrap technology \cite{Guerrieri:2018uew,Hebbar:2020ukp,Haring:2022sdp}. Additional QCD input can also be incorporated, including perturbative constraints \cite{He:2023lyy,Begel:2022kwp, Lee:2025fml, Moult:2025nhu, Mistlberger:2025lee,Chang:2025zib}, inelastic constraints \cite{Correia:2021etg,Tourkine:2023xtu,Gumus:2024lmj,Guerrieri:2024ckc,Gumus:2026mhb}, and high-energy collider data \cite{ParticleDataGroup:2024cfk}  in analogy with recent bootstrap fits of low-energy pion scattering \cite{Guerrieri:2024jkn}. These ingredients would move the framework from a universal consistency bound towards a data-driven bootstrap of realistic proton--proton scattering that could bridge the gap between the two.

A natural goal is a nonperturbative description of the Pomeron sector in QCD. The Pomeron controls the universal rise of hadronic cross-sections, yet the associated Regge singularities and resonance content remain difficult to determine from first principles. The framework developed here suggests a route to this problem based on unitarity, crossing symmetry, analyticity, and data. In this sense, forward hadronic scattering at collider energies becomes a natural target for the modern S-matrix bootstrap.

\section*{Acknowledgments}

\noindent We thank Justin Berman, Simon Caron-Huot, Hao Chen, Simon Ekhammar, Mathieu Giroux, Giulia Isabella, Kelian Häring, Enrico Hermann, Aditya Hebbar, Kyle Lee, Brian McPeak, Ian Moult, João Penedones, Junsei Tokuda, Balt van Rees, Slava Rychkov, Iain Stewart, Pedro Vieira, and Sasha Zhiboedov for useful discussions and comments on the draft. We are especially grateful to Simon Caron-Huot and Sasha Zhiboedov for their particularly valuable input. M.~C. is supported by the National Science and Engineering Council of Canada (NSERC) and the Canada Research Chair program, reference number CRC-2022-00421. A.~G.~is supported by a Royal Society funding, URF\textbackslash{R}\textbackslash221015. A.~L.~G is supported by a Royal Society University Research Fellowship,  URF\textbackslash{R1}\textbackslash241371.

\linespread{1}\selectfont
\bibliography{dual_bootstrap}
\linespread{1.1}\selectfont

\clearpage
\onecolumngrid
\phantomsection
\label{sec:supplement}
\pdfbookmark[0]{Supplemental Material}{supplement}
\begin{center}
  \large\bfseries Supplemental Material
\end{center}
\medskip
\twocolumngrid

\setcounter{section}{0}
\setcounter{equation}{0}
\setcounter{figure}{0}
\setcounter{footnote}{0}
\renewcommand{\thesection}{S.\Roman{section}}
\renewcommand{\theequation}{S.\arabic{equation}}
\renewcommand{\thefigure}{S.\arabic{figure}}
\renewcommand{\theHsection}{S.\arabic{section}}
\renewcommand{\theHequation}{S.\arabic{equation}}
\renewcommand{\theHfigure}{S.\arabic{figure}}

\section{Point-wise infinite cross-section}
\label{sec:divcross}

In this Appendix, we explicit construct a model that makes the cross-section $\sigma_\text{tot}(s)$ diverge at a single point $s \to s_0$. Consider the following Breit-Wigner model corresponding to a series of higher-spin narrow resonances with the same mass $\sqrt{s_0}$ and width $\Gamma$,
\be
\label{eq:breitwigner}
S_\ell(s) = \frac{s - s_0 - i \Gamma}{s - s_0 + i \Gamma}.
\ee
Near $s \sim s_0$ each will contribute to the cross-section in Eq. (7) in the Main Text
with
\be
1 - \Re S_\ell(s) = \frac{2 \, \Gamma^2}{(s - s_0)^2 + \Gamma^2}
\ee
and, in particular, when $s = s_0$ we have saturation of unitarity $1 - \Re S_\ell(s_0) = 2$ for all $\ell$ meaning that the cross-section diverges $\sigma_\text{tot}(s \sim s_0) \propto \sum_{\ell=0}^\infty (2\ell+1) \to \infty$.

This is a very rough model, and it is likely that for wide enough resonances $\Gamma \sim O(1)$ it violates the upper bound on $c_2$ or on the integrated cross-section $\bar{\sigma}_\text{tot}(s > s_0)$, as described in the Main Text.

We can refine the model such that $\sigma_\text{tot}(s \sim s_0) \propto \delta(s - s_0)$. This can be achieved by letting each resonance have a very small width $\Gamma \ll 1$, but having infinitely many of them contributing as $s \to s_0$.

\begin{figure}[t!]
    \centering
    \includegraphics[width=\linewidth]{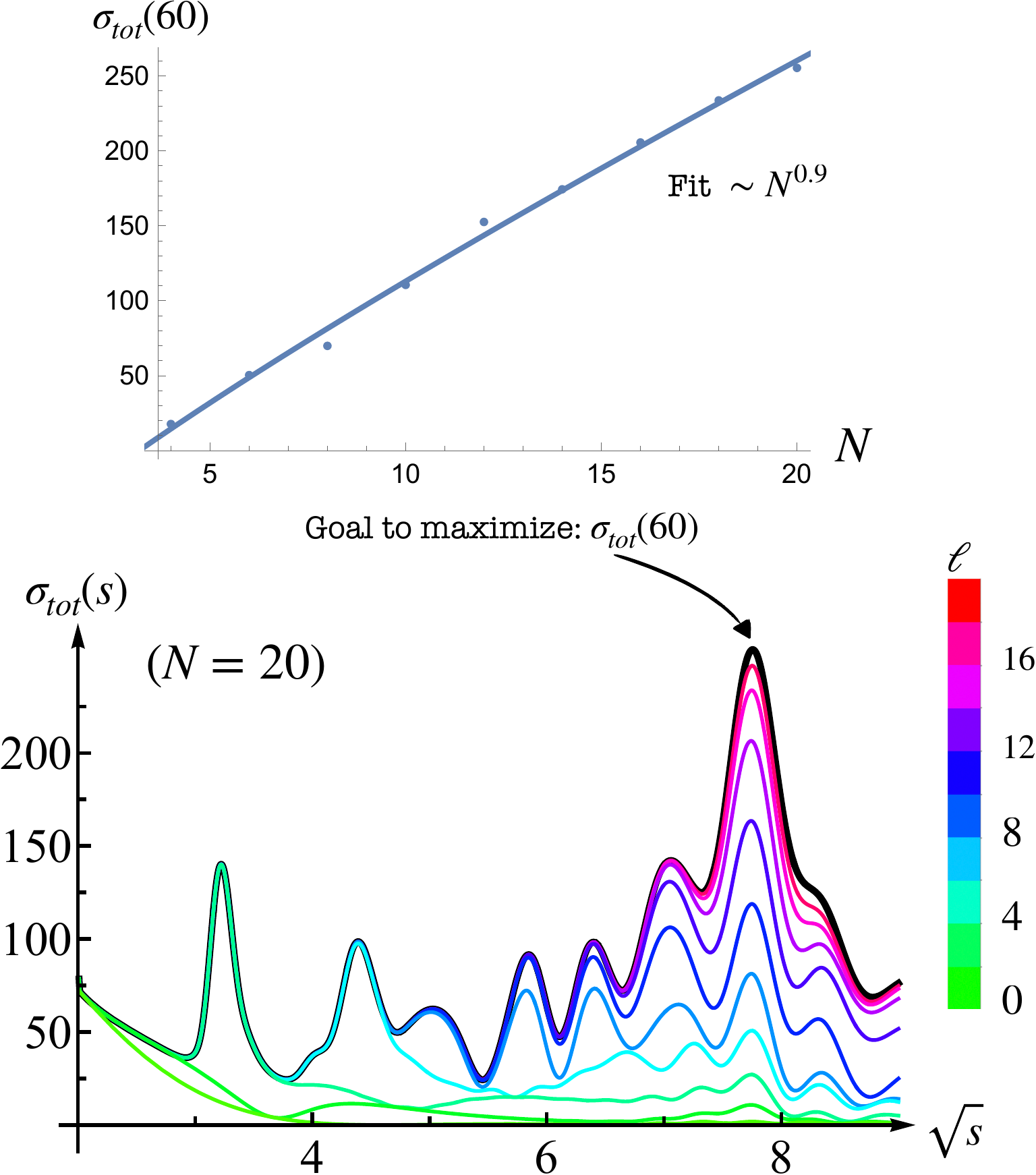}
    \caption{Direct pointwise maximization of the total cross-section at \(s = 60\). As shown in the upper panel, no strict upper bound appears to exist. The lower panel displays the cross-section profile of the extremal amplitude for {numerical truncation order} \(N = 20\). We observe the emergence of a tower of higher-spin resonances clustering around \(s = 60\). These resonances are expected to Reggeize, giving rise to additional resonances at energies away from \(s \sim 60\), as seen in the plot. Interestingly, a universal pattern emerges at lower energies, where similar peaks are found in the Froissart amplitude.}
    \label{fig:max_pointwise}
\end{figure}

Concretely, we assume the partial wave to assume the form \eqref{eq:breitwigner} up to some spin ${\ell'}$, above which we assume no further interaction, so that $S_{\ell > {\ell'}} = 1$. The cross-section close to $s \sim s_0$ is then given by the finite sum
\be
\sigma_\text{tot}(s \sim s_0) \propto \sum_{\ell = 0}^{\ell'} (2 \ell +1) \frac{2 \Gamma^2}{(s - s_0)^2 + \Gamma^2}
\ee
We find for sufficiently large ${\ell'}$
\be
\sigma_\text{tot}(s \sim s_0) \propto \frac{{\ell'} ^{2} \, \Gamma^2}{(s - s_0)^2 + \Gamma^2}
\ee
Taking $\Gamma \sim \epsilon$ and ${\ell'}^{2} \sim 1/\epsilon$, in the limit $\epsilon \to 0$ we find a point-wise divergent cross-section
\be
\sigma_\text{tot}(s\sim s_0) \propto \delta(s - s_0)
\ee
Since the delta-function is integrable, the upper bound on the integrated cross-section $\bar{\sigma}_\text{tot}(s > s_0)$ can still be respected.

We can indeed verify this numerically by directly maximizing the cross-section point-wise with the S-matrix Bootstrap. In Figure \ref{fig:max_pointwise}, we show the maximal value of $\sigma_\text{tot}(60)$ as a function of $N$. We find that the objective grows almost linearly in $N$ not showing any sign of convergence. In the same Figure, we observe a surprising universal feature: the profile of the cross-section saturating the bound on $\sigma_\text{tot}(60)$ for $N=20$ is almost identical to the profile of the extremal amplitude, Fig. 4 in the Main Text,
at energies $\sqrt{s}\ll \sqrt{60}$. This universality further supports the notion that maximizing the cross-section at a given energy requires the excitation of all spins at that scale: a goal achievable only via Reggeization of these resonances, which enhances the interaction at lower energies.

Note that it is also possible to have an accumulation of resonances in the physical region that makes the cross-section highly oscillatory (but still finite).  This phenomenon is known as \emph{Martin's pathology} \cite{Martin:933379} and, so far, has not been ruled out by basic principles.

\section{Bound on the cross-section assuming a generic kernel.}
\label{sec:bound_generic_observables}

The choice of the kernel in the definition of the integrated cross-section in Eq. 4 in the Main Text
is motivated by both physical and historical considerations.

More generally, under mild assumptions, it is possible to derive analytic bounds on any linear functional of the total cross-section defined via a test function \( \phi \) with compact support \( [a, b] \subset [4, \infty) \),
\be
\mathcal{O}[\phi] = \int\limits_4^\infty \sigma_\text{tot}(s)\, \phi(s)\, ds \equiv \int\limits_a^b \sigma_\text{tot}(s)\, \phi(s)\, ds,
\ee
provided that \( \phi \) is bounded, i.e., \( 0\leq \phi(s) \leq P \) for all \( s \in [a,b] \).\footnote{
Maximizing the cross-section at a point corresponds to choosing a delta-function kernel. Such a choice lies outside the class of admissible test functions considered here and is not covered by the analytic bounds discussed in this work. In general we do not expect a bound in this case, see Appendix \ref{sec:divcross}.
} The case \( a = 4 \) requires separate treatment. In this instance, it is convenient to define
\[
\phi(s) = (s - 4) \, \widetilde{\phi}(s),
\]
where \( \widetilde{\phi}(s) \) is regular as \( s \to 4 \).

{We first derive the bound for \(a>4\), before treating kernels whose support reaches the threshold.
Using the partial wave expansion}
we have
\begin{align*}
\mathcal{O}[\phi] &= \int_a^b ds\, \phi(s) \sum_{\ell=0}^\infty 16\pi(2\ell+1)\, \frac{1 - \Re S_\ell(s)}{(s - 4)}\\
&  \leq 16 \pi M L(L{-}1)
 \\
& + \, P \int\limits_a^b ds\, \sum_{\ell=L}^\infty \,{16\pi(2\ell+1)} \frac{1 {-} \Re S_\ell(s)}{(s - 4)},
\end{align*}
where
\be
M = \int\limits_a^b ds\, \frac{\phi(s)}{(s - 4)} < \infty,
\ee
To control the contribution from high-spin partial waves, we invoke the definition of the low-energy coefficients \( c_{2k}(t_0) \)
{
\begin{equation}
32\pi\,c_{2k}(t_0)
=
\left.
\frac{1}{2^k(2k)!}
\frac{\partial^{2k}}{\partial s^{2k}}T(s,t_0)
\right|_{s=2-t_0/2}
\end{equation}
which obey a dispersion relation
\begin{equation}
32\pi\,c_{2k}(t_0)
=
\frac{2^{1-k}}{\pi}
\int_4^\infty ds'\,
\frac{\operatorname{Im}T(s',t_0)}
{\left(s'-2+\frac{t_0}{2}\right)^{2k+1}}
\geq 0.
\end{equation}
}
After applying a series of inequalities, we arrive at
\begin{align}
&c_{2k}(t_0) \geq \nonumber\\
&\frac{\mathcal{K}_L(a, b, t_0)}{2^{k+4} \pi^2} \,
\int\limits_a^b ds\, \sum_{\ell = L}^\infty \frac{16\pi(2\ell+1) (1 - \Re S_\ell(s))}{(s - 4)},
\end{align}
with the function \( \mathcal{K}_L \) given by
\be
\mathcal{K}_L(a, b, t_0) = P_L\left(1 + \frac{2 t_0}{b - 4} \right)
\frac{\sqrt{a(a - 4)}}{\left( b - 2 + \tfrac{t_0}{2} \right)^{2k + 1}}.
\ee

Combining the results, we obtain a rigorous analytic bound on the observable \( \mathcal{O}[\phi] \),
\be
\mathcal{O}[\phi] \leq
16\pi M L(L{-}1)
+ \frac{2^{k+4} \pi^2 P\, c_{{2}k}(t_0)}{ \, \mathcal{K}_L(a, b, t_0)}.
\ee

{We now discuss the case $a=4$. We factor out the threshold
weight explicitly,
\begin{equation}
    \phi(s)=(s-4)\widetilde\phi(s),
    \qquad
    0\leq \widetilde\phi(s)\leq \widetilde P,
    \qquad s\in[4,b],
\end{equation}
where $\widetilde\phi$ is bounded and $b>4$.
The observable becomes
\begin{equation}
    \mathcal O[\phi]
    =16\pi\int_4^b ds\,\widetilde\phi(s)
    \sum_{\ell\ {\rm even}}(2\ell+1)
    \bigl(1-\operatorname{Re}S_\ell(s)\bigr).
\end{equation}
Splitting the sum at an even integer $L$ and using
$0\leq1-\operatorname{Re}S_\ell(s)\leq2$, we obtain
\begin{align}
    \mathcal O[\phi]
    &\leq 16\pi M_4 L(L-1)
    \nonumber\\
    &\quad+\widetilde P\int_4^b ds
    \sum_{\substack{\ell\geq L\\ \ell\ {\rm even}}}
    16\pi(2\ell+1)
    \bigl(1-\operatorname{Re}S_\ell(s)\bigr),
\end{align}
where
\begin{equation}
    M_4=\int_4^b ds\,\widetilde\phi(s)<\infty.
\end{equation}}

{
To bound the high-spin contribution, we use the same
dispersive coefficients $c_{2k}(t_0)$ as above.
For $k\geq1$, $0<t_0<4$, $4<s\leq b$, and $\ell\geq L$,
positivity and monotonicity give
\begin{align}
    P_\ell\!\left(1+\frac{2t_0}{s-4}\right)
    &\geq P_L\!\left(1+\frac{2t_0}{b-4}\right),
    \\
    \sqrt{\frac{s}{s-4}}
    &\geq \sqrt{\frac{b}{b-4}},
    \\
    \frac{1}{(s-2+t_0/2)^{2k+1}}
    &\geq \frac{1}{(b-2+t_0/2)^{2k+1}}.
\end{align}
Restricting the positive dispersive integral to $s\in[4,b]$
and the partial-wave sum to $\ell\geq L$ therefore yields
\begin{align}
    &c_{2k}(t_0)\geq \nn\\
    &
    \frac{\widetilde{\mathcal K}_L(b,t_0)}
         {2^{k+4}\pi^2}
    \int_4^b ds
    \sum_{\substack{\ell\geq L\\ \ell\ {\rm even}}}
    16\pi(2\ell{+}1)
    \bigl(1{-}\operatorname{Re}S_\ell(s)\bigr),
\end{align}
where
\begin{equation}
    \widetilde{\mathcal K}_L(b,t_0)
    =
    P_L\!\left(1+\frac{2t_0}{b-4}\right)
    \frac{\sqrt{b/(b-4)}}
         {(b-2+t_0/2)^{2k+1}}.
\end{equation}
Combining these inequalities gives
\begin{equation}
    \mathcal O[\phi]
    \leq
    16\pi M_4 L(L-1)
    +
    \frac{2^{k+4}\pi^2\widetilde P\,c_{2k}(t_0)}
         {\widetilde{\mathcal K}_L(b,t_0)}.
\end{equation}}

{For the integrated cross-section defined in Eq.~(4) of the
Main Text, the kernel is
\begin{equation}
    \phi(s)=\frac{s-4}{16\pi(b-4)},
    \qquad s\in[4,b].
\end{equation}
Thus $\mathcal O[\phi]=\bar\sigma_{\rm tot}(b)$,
$\widetilde P=[16\pi(b-4)]^{-1}$, and $M_4=(16\pi)^{-1}$.
Setting $k=1$, we obtain
\begin{equation}
    \bar\sigma_{\rm tot}(b)
    \leq L(L-1)
    +\frac{2\pi c_2(t_0)}
    {(b-4)\widetilde{\mathcal K}_L(b,t_0)}.
\end{equation}
Since
\begin{align}
    (b-4)\widetilde{\mathcal K}_L(b,t_0)
    =
    P_L\!\left(1+\frac{2t_0}{b-4}\right)
    \frac{\sqrt{b(b-4)}}{(b-2+t_0/2)^3}\nn\\
    =\mathcal K_L(b,t_0),
\end{align}
this reproduces Eq.~(11) of the Main Text.}

\section{Asymptotic subleading corrections to the Froissart bound}
\label{app:froissart_subleading}

We start from the right hand side bound $\Sigma_4(s,t_0,2,L)$ in Eq. (11) in the Main Text
\be
\begin{aligned}
\Sigma_4&=\ell(\ell-1)+ \frac{2\pi c_2(t_0)}{P_\ell(z_0)}
\frac{(s-2+t_0/2)^3}{\sqrt{s(s-4)}}\,,
\\
z_0&=1+\frac{2t_0}{s-4}\,.
\end{aligned}
\label{eq:main_eq_to_minimize}
\ee
We introduce $\eta$ through $z_0=\cosh\eta$ and use the standard large-$\ell$ asymptotics
\begin{align}
P_\ell(\cosh\eta)
&=
\frac{e^{(\ell+1/2)\eta}}{\sqrt{2\pi \ell\sinh\eta}}
\left[
1+O\!\left(\frac{1}{\ell\eta}\right)+O(\eta)
\right]
\nonumber\\
&=
\frac{e^y}{\sqrt{2\pi y}}
\left[
1+O\!\left(\frac{1}{y}\right)+O(\eta)
\right],
\end{align}
where in the second line we introduced
\be
\label{eq:yetal}
y=\eta\ell
\simeq
\frac{2\ell}{\sqrt{s}}\sqrt{t_0}
\equiv b_{\rm classical}\sqrt{t_0}\,,
\ee
using
\be
\label{eq:etaas}
\eta=
\frac{2\sqrt{t_0}}{\sqrt{s}}
\left[1+O(s^{-1})\right].
\ee
At large $s$ and large impact parameter, equivalently at large $y$, the bound simplifies to
\begin{equation}
    \Sigma_4=
    \frac{y^2}{\eta^2}
    +(2\pi)^{3/2}c_2(t_0)s^2\sqrt{y}\,e^{-y}
    +\dots .
\end{equation}
The dots denote terms of order
\be
O\!\left(
\frac{y}{\eta},
s^2e^{-y}\frac{1}{\sqrt y},
s^2e^{-y}\eta\sqrt y,
se^{-y}\sqrt y
\right),
\ee
which can be checked a posteriori to be subleading at the saddle point.

Let
\be
a=(2\pi)^{3/2}c_2(t_0),
\qquad
L_s\equiv \log s .
\ee
Extremizing $\Sigma_4$ with respect to $y$ gives
\begin{align}
    e^y\sqrt y
    &=
    a s^2\frac{\eta^2}{2}
    \left(1-\frac{1}{2y}\right)
\nonumber\\
    &=
    2a s t_0
    \left[
    1+O\!\left(\frac{1}{y}\right)+O(s^{-1})
    \right].
\label{eq:saddle1}
\end{align}
Taking the logarithm,
\begin{equation}
    y+\frac12\log y
    =
    L_s+\log(2at_0)+O(L{_s}^{-1}).
\end{equation}
Solving recursively, starting from $y_0=L_{s}$ and writing $y=L_s+y_1$, gives
\begin{equation}
    y_\star
    =
    L_s-\frac12\log L_s+\log(2at_0)
    +O\!\left(\frac{\log L_s}{L_s}\right).
\end{equation}
{The leading term is precisely the relation (13) in the main text, noting from \eqref{eq:yetal} that $\ell = L_\text{optimal} =  y_\star/\eta$ where $\eta$ is given by \eqref{eq:etaas}.}

Using the saddle equation to eliminate the second term in $\Sigma_4$, the value of the bound at the minimum is
\begin{equation}
    \Sigma_4^{\rm min}(s,t_0)
    =
    \frac{1}{\eta^2}
    \left[
    y_\star^2+2y_\star+O(1)
    \right].
\end{equation}
Since $1/\eta^2=s/(4t_0)+O(1)$, we obtain
\begin{align}
\Sigma_4^{\rm min}(s,t_0)
&=
\frac{s}{4t_0}
\bigg[
L_s^2-L_s\log L_s
\nonumber\\
&\hspace{0.7cm}
+2L_s\big(1+\log C(t_0)\big)
+O(\log^2 L_s)
\bigg],
\label{eq:Sigma4_fixed_t0_expansion}
\end{align}
where
\be
C(t_0)\equiv 2at_0
=4\pi\sqrt{2\pi}\,t_0c_2(t_0).
\ee
The first correction to the Froissart term, $-\frac{s}{4t_0}L_s\log L_s$, is universal. The first theory-dependent correction appears at order $sL_s$ and depends on the low-energy quantity $c_2(t_0)$.

The derivation above was performed at fixed $t_0$. If $c_2(t_0)\to c_2(4)<\infty$, the optimum over $t_0$ is obtained by setting $t_0=4$. Defining
\be
C_4\equiv 16\pi\sqrt{2\pi}\,c_2(4),
\ee
we find
\begin{align}
\Sigma_4^{\rm opt}(s)
&=
\frac{s}{16}
\bigg[
L{_s}^2-L{_s}\log L{_s}
\nonumber\\
&\hspace{0.7cm}
+2L{_s}\big(1+\log C_4\big)
+O(\log^2 L{_s})
\bigg].
\label{eq:Sigma4_finite_c2_endpoint}
\end{align}
If the physical integrated cross-section obeys
\be
\bar\sigma_{\rm tot}(s)\leq %
\Sigma_4(s),
\ee
then
\begin{align}
\bar\sigma_{\rm tot}(s)
&\leq
{\frac{s}{16}}
\bigg[
L_s^2-L_s\log L_s
\nonumber\\
&\hspace{0.7cm}
+2L_s\big(1+\log C_4\big)
+O(\log^2 L_s)
\bigg].
\label{eq:sigma_finite_c2_endpoint}
\end{align}

If instead
\be
c_2(t_0)\sim {A}(4-t_0)^{-p},
\qquad p>0,
\ee
then the minimization must also be performed with respect to $t_0$. Setting $x=4-t_0$, the terms relevant for this second minimization are
\begin{align}
\Sigma_4^{\rm min}(s,x)
&\simeq
\frac{s}{16}
\bigg[
\left(1+\frac{x}{4}\right)L_s^2
-L_s\log L_s
\nonumber\\
&\quad
+2L_s\left(
1+\log(16\pi\sqrt{2\pi}\,{A})
-p\log x
\right)
\bigg].
\end{align}
The $x$-dependent terms are therefore
\be
\frac{x}{4}L_s^2-2pL_s\log x .
\ee
Extremizing gives
\be
\frac{L_s^2}{4}-\frac{2pL_s}{x}=0,
\ee
and hence
\begin{equation}
    x_\star=4-t_{0,\star}
    =
    \frac{8p}{L{_s}}
    +
    O\!\left(\frac{\log L_s}{L_s^2}\right).
\label{eq:t0star_endpoint}
\end{equation}
Equivalently,
\be
t_{0,\star}
=
4-\frac{8p}{L_s}
+
O\!\left(\frac{\log L_s}{L_s^2}\right).
\ee
Inserting this into the logarithmic saddle equation gives
\begin{equation}
    y_\star
    =
    L_s+\left(p-\frac12\right)\log L_s+K_p
    +O\!\left(\frac{\log L_s}{L_s}\right),
\end{equation}
where
\be
K_p\equiv
\log\!\left(
\frac{16\pi\sqrt{2\pi}\,{A}}{(8p)^p}
\right).
\ee
Finally,
\begin{align}
\Sigma_4^{\rm opt}(s)
&=
\frac{s}{16}
\bigg[
L_s^2+(2p-1)L_s\log L_s
\nonumber\\
&\hspace{0.7cm}
+2L{_s}\big(1+p+K_p\big)
+O(\log^2 L_s)
\bigg].
\label{eq:Sigma4_opt_general_p}
\end{align}
Thus optimizing over $t_0$ changes the coefficient of the $L_s\log L_s$ correction from $-1$ at fixed $t_0$ to $2p-1$.

The endpoint scaling extracted in Appendix \ref{app:c2_endpoint_fit} corresponds to \(p=1\).
In this case, the optimal value of \(t_0\) approaches the endpoint as -- see also Section \ref{app:numerical_minimization}
\be
4-t_{0,\star}
=
\frac{8}{L{_s}}
+
O\!\left(\frac{\log L{_s}}{L{_s}^2}\right).
\label{eq:t0star_p1}
\ee

The optimized scalar bound therefore has the asymptotic form
\be
\Sigma_4^{\rm opt}(s)
=
\frac{s}{16}
\left[
L_s^2+L_s \log L_s+K^\prime_1 L_s+O(\log^2 L_s)
\right],
\label{eq:Sigma4_opt_p1}
\ee
where
\be
{K^\prime_1
=4+2 K_1}=
4+2\log\!\left(2\pi\sqrt{2\pi}\,A\right).
\label{eq:K1_def}
\ee
Equivalently, in the normalization used in the main text,
\be
\frac{16\pi\bar\sigma_{\rm tot}(s)}{s}
\leq
\pi
\left[
L_s^2{+}L_s\log L_s{+}K^\prime_1 L_s{+}O(\log^2 L_s)
\right].
\label{eq:sigma_opt_p1}
\ee
Thus the endpoint coefficient \(A\), extracted from the numerical bootstrap data, fixes the first \(O(L_s)\) correction to the absolute optimized scalar bound.

\section{Summary of Numerical Parameters}
\label{sec:appendix_numerics_details}

\subsection{Primal numerics}
In this Appendix, we specify the precise numerical parameters used to obtain the S-matrix Bootstrap results presented in the paper.

We use eight different foliations:
\be
P = \left\{\tfrac{20}{3}\right\} \cup P' = \left\{ \tfrac{20}{3}, 10, 20, 30, 40, 50, 60, 86 \right\}.
\ee
The foliation with \( P = 20/3 \) corresponds to the original choice used in the first S-matrix bootstrap paper~\cite{Paper3}. The explicit form of the ansatz is given by
\be
T(s,t) = \mathcal{F}_{\tfrac{20}{3}}^N(s,t) + \sum_{p \in P'} \mathcal{F}_p^{N-2}(s,t).
\ee
For the largest value used, \( N = 20 \), the total number of ansatz parameters is \( |\alpha_{a,b}| = 814 \).

Unitarity is imposed on an adaptive grid of points that depends on the specific foliation choice. Defining
\be
\mathfrak{s}_p(\rho) = \frac{8(1 + \rho^2) - p(\rho - 1)^2}{(\rho + 1)^2},
\ee
the full unitarity grid is given by
\be
\begin{aligned}
\mathcal{U}_\text{grid} &=
\left( \bigcup_{p \in P'} \left\{ \mathfrak{s}_p(\rho) \,\middle|\, \rho \in \rho_\text{grid}^2 \right\} \right)
\\ &\quad {}\cup
\left\{ \mathfrak{s}_{\tfrac{20}{3}}(\rho) \,\middle|\, \rho \in \rho_\text{grid}^1 \right\},
\end{aligned}
\ee
where the sets \( \rho_\text{grid}^1 \) and \( \rho_\text{grid}^2 \) are defined by
\be
\rho_\text{grid}^1 = \left\{ e^{i\phi} \,\middle|\, \phi \in \mathcal{G}_{300} \right\}, \quad
\rho_\text{grid}^2 = \left\{ e^{i\phi} \,\middle|\, \phi \in \mathcal{G}_{150} \right\},
\ee
and
\be
\mathcal{G}_n = \frac{\pi}{2} \left(1 + \cos\left( \frac{\pi k}{n + 1} \right) \right), \quad k = 1, \dots, n.
\ee

Unitarity is imposed for all partial waves up to \( \ell = {\ell_\text{max}} \equiv 18 \), via the condition
\be
|S_\ell(s)|^2 \leq 1, \quad s \in \mathcal{U}_\text{grid}.
\ee
The total number of unitarity constraints is \( |\mathcal{U}_\text{grid}| = {1350} \). We have verified that decimating the grid (e.g., by retaining only one out of every four points) does not significantly affect the numerical results, and can be useful for accelerating the solution of the bootstrap optimization problem.

Using a higher spin cutoff \( {\ell_\text{max}} > 18 \) does not modify the results obtained with the values of \( N \) considered in this work.\footnote{
We remind the reader that the optimal solution is obtained in the double-scaling limit: first sending \( {\ell_\text{max}} \to \infty \) at fixed \( N \), and then taking \( N \to \infty \). It is therefore important to choose a sufficiently large value of \( {\ell_\text{max}} \) for each fixed \( N \).
}

The inclusion of improved positivity constraints is essential for both the convergence of the $S$-matrix bounds and the stability of the optimal solution. These constraints, see for instance \cite{EliasMiro:2022xaa},
are evaluated for all \( s \in \mathcal{U}_\text{grid} \) and for a dense set of values of \( t \in [0, 4) \), chosen using a grid that accumulates near \( t = 4 \).

{
\subsection{Dual bound on \texorpdfstring{$c_2(t_0)$}{c2(t0)}}
\label{sec:SMdual}
In this Appendix we describe the dual optimization behind the red exclusion
region of Fig.~2 in the Main Text. The numerical bootstrap of the previous
sections is \emph{primal}: it constructs explicit amplitudes, so each truncation
order $N$ yields an allowed point, and $\max_{\mathcal A} c_2(t_0)$ is approached
from below as $N\to\infty$. The dual method works from the outside instead: it
produces a linear functional --- a \emph{certificate} --- which proves that no
amplitude compatible with analyticity, crossing and unitarity can have $c_2(t_0)$
above a computable number. By weak duality \emph{any} feasible dual point is a
rigorous upper bound: truncating the dual problem (keeping finitely many
constraint equations and a finite-dimensional space of functionals) can only
weaken the bound, never invalidate it.
The construction follows Refs.~\cite{Guerrieri:2021tak,Guerrieri:2023qbg, EliasMiro:2023fqi}.}

{
\emph{Partial waves and unitarity.} With $t(z)=-(s-4)(1-z)/2$ and
$\rho(s)=\sqrt{(s-4)/s}$ we define
\begin{align}
f_J(s)&=\frac{1}{32\pi}\int_{-1}^{1}\!dz\,P_J(z)\,T\big(s,t(z)\big),
\label{eq:SMpw}\\
S_J(s)&=1+i\rho(s)f_J(s),\nonumber
\end{align}
which is Eq.~(5) of the Main Text, so that
$T(s,t)=16\pi\sum_\ell(2\ell+1)P_\ell(z)f_\ell(s)$ with only even $\ell$ for
identical scalars. Unitarity, $|S_J(s)|^2\le1$, says that at every energy the
partial wave lies in a disk of the complex plane,
\begin{equation}
f_J(s)\in\mathcal D_s:\qquad 2\operatorname{Im} f_J(s)\;\ge\;\rho(s)\,|f_J(s)|^2 ,
\label{eq:SMdisk}
\end{equation}
centred at $i/\rho$ with radius $1/\rho$. Inserting the partial-wave expansion
of $\operatorname{Im}T(v,t_0)$ into Eq.~(10) of the Main Text writes the observable as
a manifestly positive functional of the absorptive parts,
\begin{align}
c_2(t_0)&=\sum_{\ell\,{\rm even}}\int_4^{\infty}\! dv\;
\mathcal C_\ell(v;t_0)\,\operatorname{Im} f_\ell(v),
\label{eq:SMc2disp}\\
\mathcal C_\ell(v;t_0)&=\frac{2\ell+1}{2\pi}\,
\frac{P_\ell\!\big(1+\tfrac{2t_0}{v-4}\big)}{\big(v-2+\tfrac{t_0}{2}\big)^{3}}\;>\;0 .
\nonumber
\end{align}
Since every term enters with a positive weight, an \emph{upper} bound on
$c_2(t_0)$ cannot follow from positivity alone: it must use the equations that
tie the absorptive parts to the real parts of the partial waves.}

{\emph{Analyticity and the Roy-type equations.} These equations are obtained
from the twice-subtracted fixed-$t$ dispersion relation in the form
\begin{multline}
T(s,t)=T(\bar s,\bar t)+\frac{1}{\pi}\int_4^{\infty}\! dv\,
\Big[\operatorname{Im}T(v,t)\,K(v;s,t,\bar t)\\
+\operatorname{Im}T(v,\bar t)\,K(v;t,\bar t,\bar s)\Big],
\label{eq:SMdisp}
\end{multline}
\begin{equation}
K(v;s,t,\bar t)=\frac{1}{v\!-\!s}+\frac{1}{v\!-\!4\!+\!s\!+\!t}-\frac{1}{v\!-\!\bar t}-\frac{1}{v\!-\!4\!+\!t\!+\!\bar t},
\label{eq:SMK}
\end{equation}
where $(\bar s,\bar t)$ is a fixed point on the crossing-symmetric line
$s=u$ inside the Mandelstam triangle, $\bar s=2-\bar t/2$ with $0\le\bar t<4$.
The first line of Eq.~(\ref{eq:SMdisp}) is the fixed-$t$ relation written
symmetrically in $s\leftrightarrow u$ ($u=4-s-t$) and subtracted at $s=\bar t$:
the kernel $K$ vanishes there and decays as $v^{-3}$ at large $v$, so two
subtractions are effectively in place and the only unknown is the subtraction
function $T(\bar t,t)$. Crossing symmetry, $T(\bar t,t)=T(t,\bar t)$, identifies
it with the amplitude on the fixed-$\bar t$ line, where the same dispersion
relation applies, now subtracted at the symmetric point $\bar s$ (note
$4-\bar s-\bar t=\bar s$): this is the second line, and it leaves a single
unknown constant, the value $T(\bar s,\bar t)$ of the amplitude inside the
Mandelstam triangle (for $\bar t=4/3$, the amplitude at the crossing-symmetric
point). Projecting the real part of Eq.~(\ref{eq:SMdisp}) with $P_J(z)$ and
expanding both absorptive parts in partial waves gives the Roy-type
equations~\cite{Roy:1971tc,Guerrieri:2021ivu}
\begin{multline}
\operatorname{Re} f_J(s)=\frac{\delta_{J0}}{16\pi}\,T(\bar s,\bar t)\\
+\sum_{\ell\,{\rm even}}\;\mathrm{P}\!\!\int_4^{\infty}\! dv\;
k_{\ell J}(v,s)\,\operatorname{Im} f_{\ell}(v),
\label{eq:SMroy}
\end{multline}
\begin{multline}
k_{\ell J}(v,s)=\frac{2\ell+1}{2\pi}\int_{-1}^{1}\!dz\,P_J(z)\\
\times\Big[
P_\ell\!\big(1+\tfrac{2t}{v-4}\big)K(v;s,t,\bar t)\\
+P_\ell\!\big(1+\tfrac{2\bar t}{v-4}\big)K(v;t,\bar t,\bar s)\Big]_{t=t(z)},
\label{eq:SMkernel}
\end{multline}
with principal-value integrals. For odd $J$ the left-hand side of
Eq.~(\ref{eq:SMroy}) vanishes identically ($T$ is even in $z$), and the
equations become sum rules on the absorptive parts. The equations hold where
every ingredient is under control: the momentum transfers $t(z)$ must lie in
the domain of validity of the fixed-$t$ dispersion relations~\cite{Martin:1965jj}
and inside the Lehmann--Martin ellipse of every absorptive part, so that the
partial-wave sums in Eq.~(\ref{eq:SMkernel}) converge; the latter requires
$t>-v$ for all $v\ge4$, i.e.\ $t\ge-4$. For even $J$ the $t\leftrightarrow u$
symmetry of the integrand lets one project over $z\in[0,1]$ only, i.e.\
$t\ge-(s-4)/2$, so the even equations are used for $4\le s\le12$; the odd ones
need the full range and are used for $4\le s\le8$.}

{\emph{The dual problem.} The primal problem is: maximize $c_2(t_0)$ of
Eq.~(\ref{eq:SMc2disp}) over the real functions $\operatorname{Re}f_J$,
$\operatorname{Im}f_J$ and the constant $T(\bar s,\bar t)$, subject to the equations
$a_J(s)\equiv\text{[lhs]}-\text{[rhs]}$ of Eq.~(\ref{eq:SMroy})$\,=0$ for
$J\le \ell^\text{max}_e$ (even) and $J\le \ell^\text{max}_o$ (odd), and to unitarity (\ref{eq:SMdisk}) for
all spins and energies. We introduce a multiplier function $w_J(s)$ for each
retained equation, supported on $4\le s\le12$ (even $J$) or $4\le s\le 8$
(odd $J$), and form the Lagrangian
$\Lambda=c_2(t_0)+\sum_J\int ds\,w_J(s)\,a_J(s)$, which equals $c_2(t_0)$ on
the constraint space. Exchanging the orders of integration,
\begin{multline}
\Lambda=-\frac{T(\bar s,\bar t)}{16\pi}\int\! ds\,w_0(s)\\
+\sum_{J\,{\rm even}}\int_4^{12}\! ds\,w_J(s)\operatorname{Re} f_J(s)\\
-\sum_{\ell\,{\rm even}}\int_4^{\infty}\! dv\,N_\ell(v)\operatorname{Im} f_\ell(v),
\label{eq:SMlagr}
\end{multline}
\begin{equation}
N_\ell(v)=\sum_J\mathrm{P}\!\!\int\! ds\,w_J(s)\,k_{\ell J}(v,s)-\mathcal C_\ell(v;t_0).
\label{eq:SMN}
\end{equation}
The unknown constant drops out once we impose the first dual constraint,
\begin{equation}
\int\! ds\,w_0(s)=0 ,
\label{eq:SMw0}
\end{equation}
so that the resulting bound holds whatever the value of $T(\bar s,\bar t)$.
Equation~(\ref{eq:SMlagr}) is an identity on the constraint space; the bound
follows by maximizing its right-hand side over unitarity alone, energy by
energy and spin by spin, since $\Lambda$ depends on each $f_\ell(v)$ only
through the linear form $w_\ell(v)\operatorname{Re} f_\ell(v)-N_\ell(v)\operatorname{Im}
f_\ell(v)$ (with $w_\ell\equiv0$ for $\ell>\ell^\text{max}_e$ or $v>12$). Two cases arise.
Where no multiplier acts, the form reduces to $-N_\ell(v)\operatorname{Im} f_\ell(v)$
with $\operatorname{Im} f_\ell\ge0$: it suffices to require
\begin{equation}
N_\ell(v)\ \ge\ 0
\qquad\text{for all }(\ell,v)\text{ with }w_\ell(v)=0 ,
\label{eq:SMpos}
\end{equation}
and those terms can be dropped. Where a multiplier acts, the maximum over the
disk (\ref{eq:SMdisk}) is elementary,
$\max_{f\in\mathcal D_v}\big[w\operatorname{Re}f-N\operatorname{Im}f\big]
=\big(\sqrt{w^2+N^2}-N\big)/\rho$. Altogether
\begin{equation}
c_2(t_0)\ \le\ \sum_{\substack{J\,{\rm even}\\ J\le \ell^\text{max}_e}}\int_4^{12}\! ds\;
\frac{\sqrt{w_J(s)^2+N_J(s)^2}-N_J(s)}{\rho(s)}
\label{eq:SMdualfun}
\end{equation}
for every choice of multipliers obeying (\ref{eq:SMw0})--(\ref{eq:SMpos}).
To minimize the right-hand side with a semidefinite-programming solver we
introduce for each $J\le \ell^\text{max}_e$ a slack function $X_J(s)$ bounding the
integrand; $X\ge(\sqrt{w^2+N^2}-N)/\rho$ is equivalent to
\begin{equation}
\begin{pmatrix}
X_J & \dfrac{w_J}{2\sqrt{\rho}}\\[2mm]
\dfrac{w_J}{2\sqrt{\rho}} & \dfrac{\rho X_J+2N_J}{4}
\end{pmatrix}\;\succeq\;0 ,
\label{eq:SMblock}
\end{equation}
which is linear in $(X_J,w_J,N_J)$, and the certified bound is
\begin{equation}
c_2(t_0)\ \le\ \sum_{\substack{J\,{\rm even}\\ J\le \ell^\text{max}_e}}\int_4^{12}\! ds\; X_J(s).
\label{eq:SMbound}
\end{equation}
Minimizing (\ref{eq:SMbound}) over the multipliers and slacks subject to
(\ref{eq:SMw0}), (\ref{eq:SMpos}) and (\ref{eq:SMblock}) is a semidefinite
program. Every feasible point --- optimal or not --- is a valid upper bound on
$c_2(t_0)$ for the full, untruncated space of amplitudes, and at the optimum
the eigenvector of the singular block reconstructs the extremal partial waves,
$S_J=(N_J+i\,w_J)/\sqrt{w_J^2+N_J^2}$ wherever unitarity is saturated.}

{\emph{Numerical implementation.} We take $(\ell^\text{max}_e,\ell^\text{max}_o)=(6,3)$: multipliers for
the even equations $J=0,2,4,6$ and the odd sum rules $J=1,3$. Each even
$w_J$ is a Chebyshev polynomial of degree $20$ in $x=(s-8)/4\in[-1,1]$, each
odd one a degree-4 polynomial on $[4,8]$, all vanishing at threshold; the
slacks $X_J$ are degree-40 polynomials vanishing as $(s-4)^J$ at threshold,
plus for $J=0$ a term $\beta/\sqrt{s-4}$ with $\beta\ge0$, which the threshold
behaviour of the S-wave requires. This gives $240$ dual variables. The blocks
(\ref{eq:SMblock}) are imposed on a $500$-point Chebyshev grid of $[4,12]$.
The positivity conditions (\ref{eq:SMpos}) are imposed for the even spins
$\ell\le26$: on a $1000$-point grid of $[4,12]$ for $\ell>6$, on an $80$-point
grid of the outer arc $v>12$ for all $\ell$, and at threshold through the
finite limits of $(v-4)^\ell N_\ell(v)$ as $v\to4$ (for $\ell\le30$). The
infinite tower $\ell\to\infty$ is closed by the positivity of the coefficients
of its two exponentially growing channels: the forward one, driven by
$P_\ell(1+2\bar t/(v-4))$ in the second term of Eq.~(\ref{eq:SMkernel}) and
imposed on a $500$-point grid of $v\ge 8-\bar t$, and the backward one, driven
by $P_\ell(1+2t/(v-4))$ at the endpoint $t=-4$ of the projection and imposed
at $s=12$.}

{The program is solved with \texttt{SDPB}~\cite{Landry:2019qug} inside an
iterative constraint-generation loop: solve on a seed subset of the grids,
sweep the full constraint set, add the violated constraints, and repeat until
the sweep finds none. All kernel integrals are precomputed once in
arbitrary-precision ball (interval) arithmetic, and the converged dual vector
is certified by re-evaluating every constraint in ball arithmetic, so the final
inequality (\ref{eq:SMbound}) is established with rigorous arithmetic
throughout.
The subtraction point $\bar t$ of the equations and the momentum transfer
$t_0$ of the observable need not coincide, but the large-spin closure requires
$\bar t\ge t_0$: the forward growth $P_\ell(1+2t_0/(v-4))$ of the objective in
Eq.~(\ref{eq:SMN}) can only be cancelled by the $P_\ell(1+2\bar t/(v-4))$
growth of the kernels. We therefore use $\bar t=4/3$ for all $t_0\le4/3$ and
$\bar t=t_0$ above. At the overlap $t_0=4/3$ the two sets of tables return the
same bound to all quoted digits, $c_2\le1.0993768$, a nontrivial cross-check
of the kernel construction.}

{\emph{Results.} Table~\ref{tab:SMdual} lists the certified dual bounds at $25$
values of $t_0\in[0,3.95]$; the red region of Fig.~2 in the Main Text is their
pointwise exclusion. Three features are worth recording. First, the dual curve
tracks the extrapolated primal maximum from above across the whole range, within $15\%$ for $1\le t_0\le3.9$; the gap is the combined truncation error of both methods (note also that the two computations make different
analyticity assumptions: the dual uses only the fixed-$t$ dispersion relations
(\ref{eq:SMdisp}) on their axiomatic domain, while the primal ansatz enjoys
maximal analyticity, so the dual bound applies to the larger space). The gap
is widest at small $t_0$, where the bound flattens at $c_2\lesssim0.19$
against a primal value $\simeq0.08$. Second, toward the endpoint the dual
bound diverges: fitting the last four points gives
 $c_2^{\rm dual}(t_0)\simeq3.8/(4-t_0)^{0.98}$, in agreement with the endpoint exponent $p=1$ and with the primal coefficient $A=3.7\pm0.3$ of Sec. \ref{app:c2_endpoint_fit} (the imprint of the spin-two threshold state).
Third,
since enlarging $(\ell^\text{max}_e,\ell^\text{max}_o)$ or the multiplier degree can only lower the bound,
all numbers in Table~\ref{tab:SMdual} remain valid as the dual truncation is
refined.}

\begin{table}[t]
\centering
\begin{tabular}{c c @{\hspace{8mm}} c c}
\hline\hline
$t_0$ & $c_2(t_0)\le$ & $t_0$ & $c_2(t_0)\le$ \\
\hline
$0$     & $0.19369791$ & $2.1$  & $2.0431446$ \\
$0.1$   & $0.19293034$ & $2.4$  & $2.5359947$ \\
$0.15$  & $0.19683345$ & $2.8$  & $3.4490649$ \\
$0.2$   & $0.20409037$ & $3.2$  & $5.1167758$ \\
$0.3$   & $0.23056772$ & $3.35$ & $6.2314328$ \\
$0.4$   & $0.27487389$ & $3.5$  & $7.9920379$ \\
$0.6$   & $0.41041555$ & $3.6$  & $9.8850227$ \\
$0.8$   & $0.57750022$ & $3.7$  & $13.028414$ \\
$1.0$   & $0.76219122$ & $3.8$  & $19.301618$ \\
$1.2$   & $0.96057707$ & $3.85$ & $25.570806$ \\
$4/3$   & $1.0993768$  & $3.9$  & $38.111729$ \\
$1.5$   & $1.2813011$  & $3.95$ & $75.856062$ \\
$1.8$   & $1.6363058$  &        &             \\
\hline\hline
\end{tabular}
\caption{Certified dual upper bounds on $c_2(t_0)$ at dual truncation
$(\ell^\text{max}_e,\ell^\text{max}_o)=(6,3)$, multiplier degree $20$. Each entry is a rigorous exclusion:
no unitary, crossing-symmetric amplitude obeying the dispersion relation
(\ref{eq:SMdisp}) exceeds it.}
\label{tab:SMdual}
\end{table}

\section{Extrapolation of \texorpdfstring{\(c_2(t_0)\)}{c2(t0)}}
\label{app:c2_endpoint_fit}

In this appendix we describe the numerical extraction of the endpoint behaviour of
\[
c_2^{\max}(t_0)\equiv \max_{\mathcal A}c_2(t_0),
\]
which enters the optimized finite-energy bound. The procedure has two steps: first we extrapolate the bootstrap cutoff \(N\to\infty\) at fixed \(t_0\), and then we fit the endpoint behaviour \(t_0\to4^-\).

{For each value of $t_0$ the numerical bootstrap gives a sequence
$c^{\max}_{2,N}(t_0)$, $N=6,\dots,20$, which is non-decreasing in $N$
because the ansatz spaces are nested. We extrapolate it to $N\to\infty$
with a family of nine fit forms in $x=1/N$: quadratic and cubic polynomials
constrained to be monotonic on the fitted range, a linear polynomial, a
power law $c_\infty-b\,N^{-p}$ and a geometric law $c_\infty-b\,r^N$, each
fitted from two choices of the smallest $N$ included ($N\ge8$ or $10$ for
the cubic, $N\ge10$ or $12$ for the others, $N\ge14$ for the linear one).}

{Figure~S.2 shows the data against $1/N$ together with the five main forms
and their intercepts. Since the data are exact, the quality of a form is
measured not by its residuals but by its ability to extrapolate: we score
each form by cross-validation, fitting it to $N\le16$ only and comparing its
predictions for the computed points $N=18$ and $20$ with the data,
$\epsilon_i$ being the rms relative error of the two predictions. The
extrapolated value is the weighted mean of the nine intercepts with weights
$w_i=1/\max(\epsilon_i,\epsilon_0)^2$, $\epsilon_0=0.2\%$, and its
uncertainty is the weighted standard deviation; the floor $\epsilon_0$
prevents a form that happens to pass through the last two points from
dominating. Away from the endpoint the fast-converging forms predict the
last points to about $0.1\%$ and the uncertainty is $2\%$; it grows to
$5$--$7\%$ for $3.7\lesssim t_0\lesssim3.9$ and to $30\%$ at the last point
$t_0=95/24$, where every form fails at the $3$--$6\%$ level.}

\begin{figure}[h!]
    \centering
    \includegraphics[width=\linewidth]{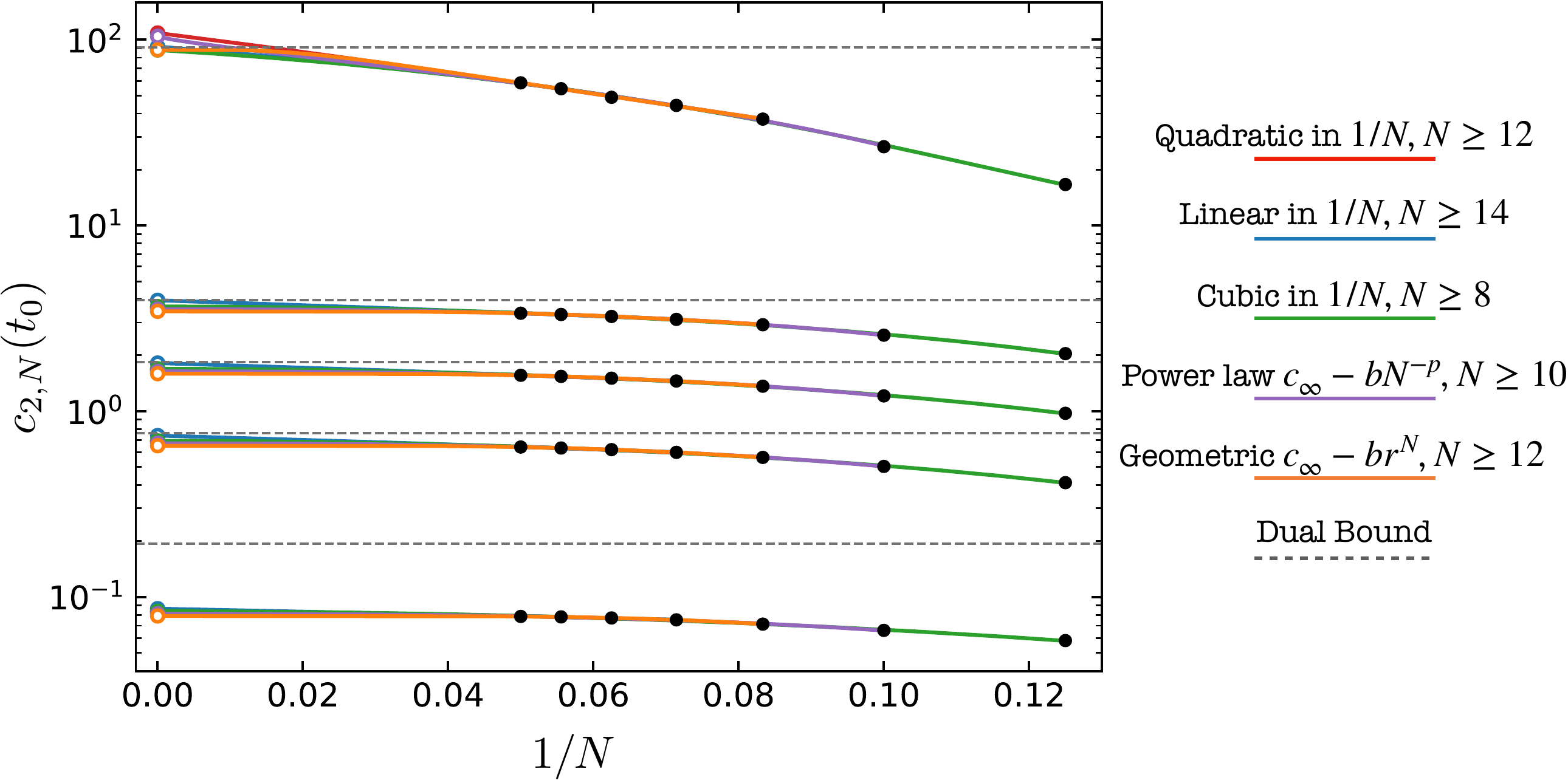}
    \caption{{Bootstrap data $c^{\max}_{2,N}(t_0)$ against $1/N$ for
$t_0=0,\,1,\,1.96,\,2.96,\,3.96$ (black points, $N=8,\dots,20$), with the
five main extrapolation forms and their intercepts at $1/N=0$: quadratic in
$1/N$, $N\ge12$ (red); linear, $N\ge14$ (blue); cubic, $N\ge8$ (green);
power law, $N\ge10$ (purple); geometric, $N\ge12$ (orange). The dashed line
is the dual bound of Sec.~S.IV.}}
    \label{fig:extrapolation_example}
\end{figure}

\begin{figure*}[t!]
\centering    \includegraphics[width=\textwidth]{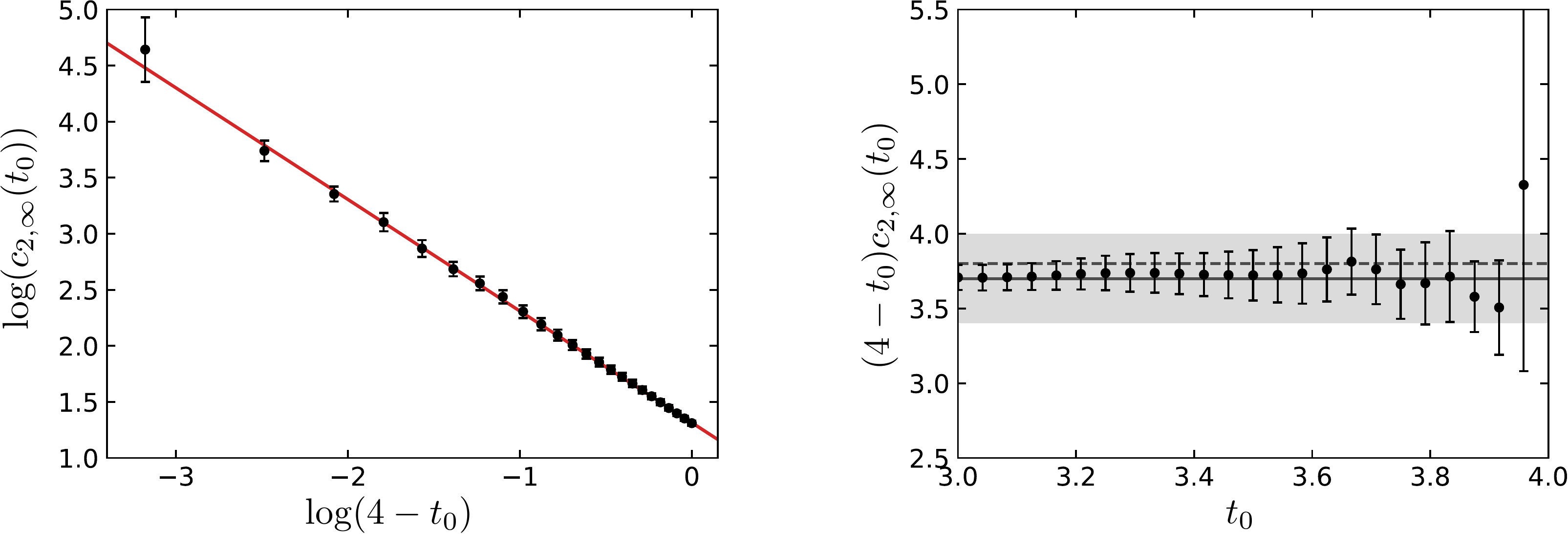}
\caption{{Endpoint extraction. Left: the extrapolated
$c^{\max}_{2,\infty}(t_0)$ against $4-t_0$ on logarithmic axes, with the
cross-validated uncertainties and the weighted linear fit, whose slope gives
$p$. Right: the rescaled quantity $(4-t_0)\,c^{\max}_{2,\infty}(t_0)$; the
band is $A=3.7\pm0.3$ and the dashed line the dual estimate
$A_{\rm dual}\simeq3.8$.}}
    \label{fig:c2_endpoint_fit}
\end{figure*}

{We then study the endpoint $t_0\to4^-$. Writing $\delta=4-t_0$, Fig.~S.3
(left) shows the extrapolated values against $\delta$ on logarithmic axes;
a linear fit weighted by the inverse variances, in which the near-endpoint
points carry little weight, gives
\begin{equation}
p = 1.00\pm0.02 ,
\end{equation}
namely $c^{\max}_{2,\infty}(t_0)\sim A/(4-t_0)$. The coefficient $A$ is
obtained from the rescaled function $G(\delta)=\delta\,c^{\max}_{2,\infty}
(4-\delta)$ (Fig.~S.3, right) by a quadratic fit in $\delta$ on
$5/24\le\delta\le1$, again weighted by the inverse variances,
\begin{equation}
A = 3.7\pm0.3 ,
\end{equation}
where the uncertainty is the propagated point-by-point uncertainty. The
same rescaling applied to the dual bound of Sec.~S.IV gives the independent
estimate $A_{\rm dual}\simeq3.8$, compatible within the uncertainty (dashed
line in Fig.~S.3). Since $A$ enters the finite-energy bound only through
$\log A$, this uncertainty is immaterial for Figs.~1 and~3.}

\section{Numerical minimization of the finite energy bound}
\label{app:numerical_minimization}

\begin{figure*}
   \centering
    \includegraphics[width=0.9\linewidth]{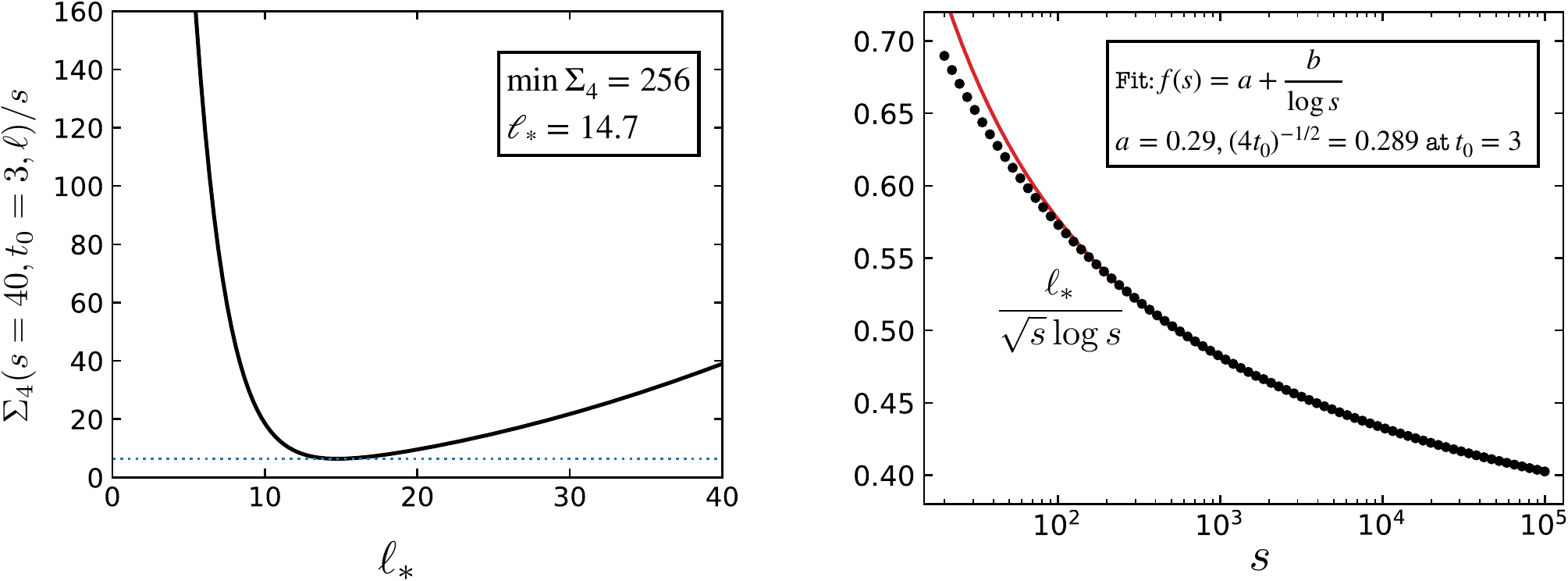}
    \caption{
    Numerical minimization in spin of the finite energy bound in Eq.~(11) of the Main Text.
    Left: profile of the finite energy bound $\Sigma_4$ as a function of $\ell$ at fixed $s=40$ and $t_0=3$.
    Right: optimal spin $\ell_\star$ as a function of $s$, compared with the universal prediction $\ell_\star \sim (4t_0)^{-1/2}\sqrt{s}\log s$.
    }
   \label{fig:figL}
\end{figure*}

\begin{figure*}
    \centering
    \includegraphics[width=0.9\linewidth]{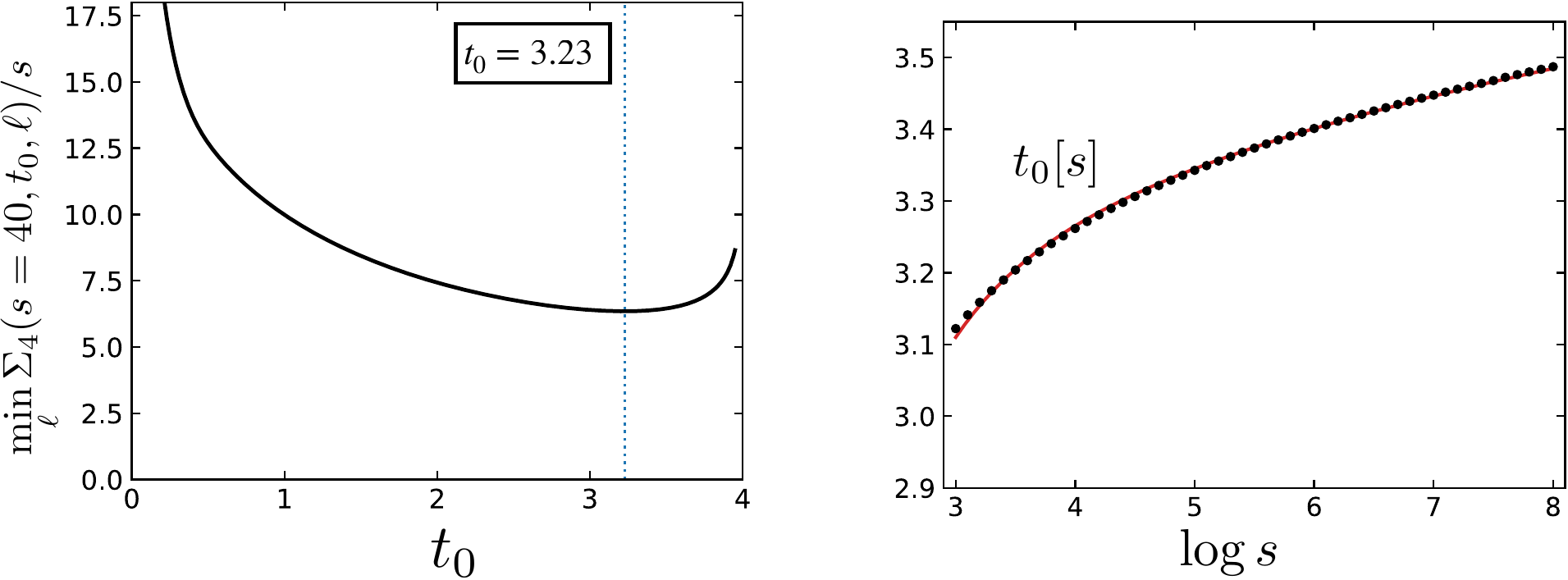}
    \caption{
    Numerical minimization in $t_0$.
    Left: profile of the bound after minimization in $\ell$, shown as a function of $t_0$ at fixed $s=40$.
    Right: optimal value of $t_0$ as a function of $s$, fitted with the asymptotic form $4-a/\log s+b\,\log\log s/\log^2 s$.
   The fit gives $a=7.7$, close to the predicted value $a^{\rm pred}=8$.
    }
    \label{fig:figt0}
\end{figure*}

To derive the numerical bound in Fig.~1 of the Main Text, we need to minimize Eq.~\eqref{eq:main_eq_to_minimize} respectively in $\ell$ and $t_0$.
This minimization, at finite $s$, can be done numerically.
{Since the dependence on $t_0$ is not analytic but enters through the numerical bound on $c_2(t_0)$, we first interpolate the certified dual values of Table I (Sec. \ref{sec:SMdual}) and then use this interpolation to numerically minimize the bound, so that the curve of Fig. 1 is a rigorous bound at every energy. Using the extrapolated primal values of Sec. \ref{app:c2_endpoint_fit} instead changes the minimum by less than $2\%$ over the whole energy range ($1.8\%$ at $\sqrt s=10$ GeV, $0.6\%$ at 13.6 TeV).}

In Fig.~\ref{fig:figL}, we show on the left the profile of the bound in Eq. (11) in the Main Text as a function of $\ell$ at fixed $s=40$ and $t_0=3$.
As a check, we can extract the optimal value of $\ell$ at fixed $t_0$, as a function of $s$, and verify the universal prediction that $\ell_\star\sim \sqrt{s}\log s$, with coefficient given by $(4t_0)^{-1/2}$.
As one can see from the figure on the right, the prediction is accurately verified.

{In Fig. S.5, we study the harder minimization in $t_0$, which depends on the numerical bound on $c_2(t_0)$.}
On the left, we show the profile of the minimum with respect to $\ell$ of $\Sigma_4$ at fixed $s=40$, from which we can extract the optimal value of $t_0$.
For each fixed $s$, we can then plot the optimal $t_0(s)$ and check the prediction given in Sec.~\ref{app:froissart_subleading}.
We fit the numerical data on the right of the figure with a function of the form
\begin{equation}
    t_0^{\text{fit}}(s)=4-\frac{a}{\log s}+b\frac{\log \log s}{\log^2 s},
\end{equation}
{which yields $a = 7.7$, not far from the predicted value $a^{\rm pred}=8$.}
This calculation is a nontrivial consistency check of the prediction $p=1$ {for the endpoint divergence of the bound on $c_2(t_0)$.}

\section{Regge behavior and Chew-Frautschi plot}
\label{appendix:Froissart_amplitude}

\begin{figure*}
    \centering
    \includegraphics[width=\linewidth]{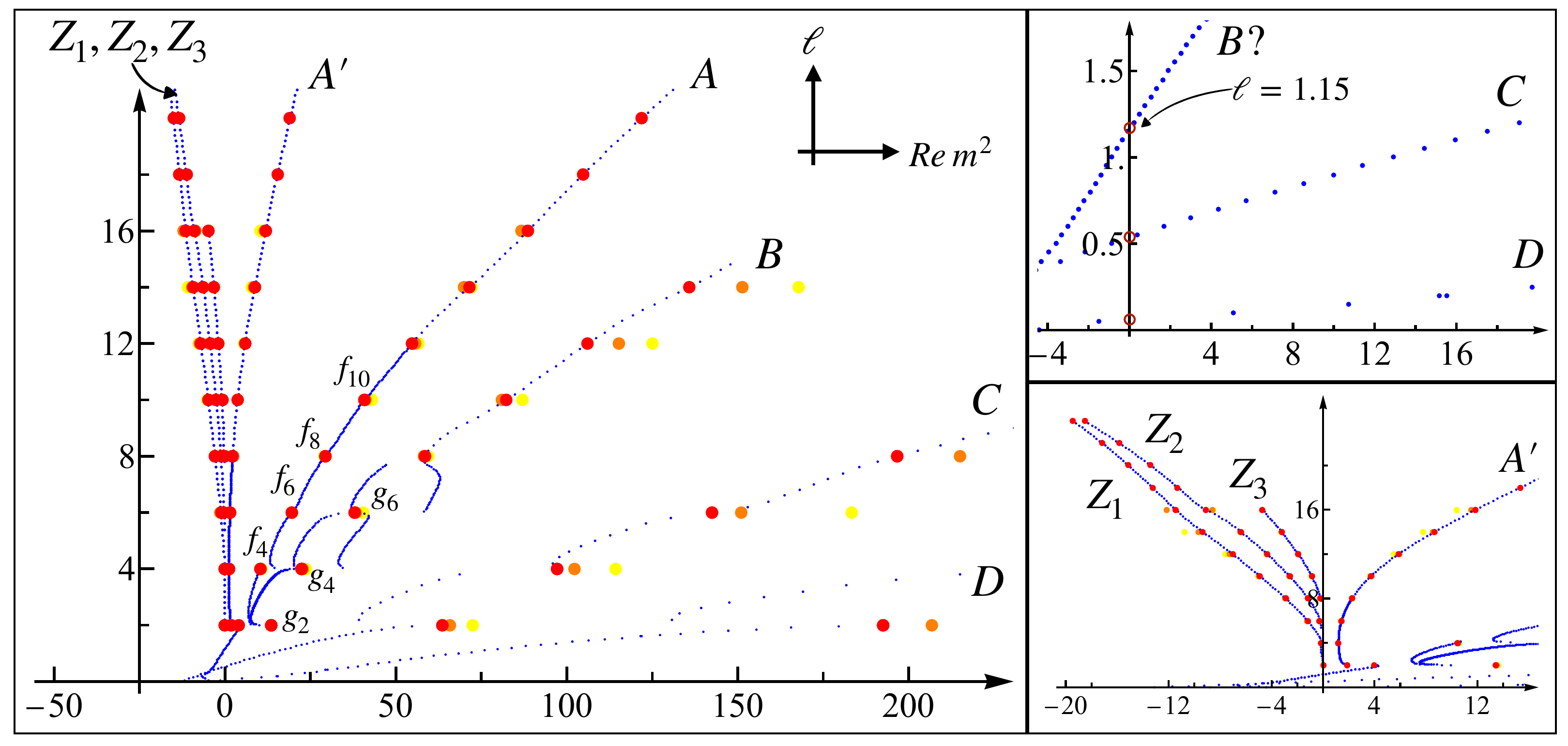}
    \caption{Chew-Frautschi plot of the Froissart amplitude. Dots colored in red, orange, and yellow denote even integer spins respectively for $N=20,18,16$, corresponding to physical particles. Blue dots denote the particles showing up at real values of the spin arranging into Regge trajectories. We denote with $f_\ell$, and $g_\ell$ the {resonances} visible in Figure {4 of the main text}.
    The rest of the particles are undetectable looking at the physical region.  The trajectories $Z_i$, and $A^{(\prime)}$, are reminiscent of trajectories predicted in the 1970s in connection to the saturation of the Froissart bound as discussed in the text.  These are stable in $N$, while the remaining trajectories appearing at large $s$ are still far from converging. The cusps and branchings of the analytically continued spin are likely due to convergence issues. The inset at the top-right corner shows the three trajectories intersecting the real axis $\Re m^2=0$. We are tempted to identify $B$ as the \emph{Pomeron} trajectory, due to its intercept close to one $\ell\sim 1.15$. Sub-leading intercepts are at $\ell\sim0.53$, and $\ell\sim 0.06$. }
    \label{fig:chew_frautschi}
\end{figure*}

\noindent In this section we determine the Chew-Frautschi plot of the extremal amplitude. To identify the location of a resonance we solve $S_\ell(s)=0$ for complex $s$, corresponding to a pole in the second Riemann sheet.

Owing to the analyticity of our expression in Eq.~(16) of the Main Text  we can further analytically continue the partial wave away from integer $\ell$ via the Froissart-Gribov formula (see e.g. \cite{Acanfora:2023axz} for details),
\be
\label{eq:FG}
S_\ell(s)=1\!+\!\frac{i}{4 \pi^2}\int_4^\infty Q_\ell(1+\tfrac{2t}{s-4}) \, \frac{\Disc_t T(s,t)} {\sqrt{s(s-4)}}\,dt.
\ee

\noindent The result of our analysis is shown in the Chew-Frautschi plot in Figure \ref{fig:chew_frautschi}. We observe a variety of resonances which align along approximately smooth Regge trajectories, up to the expected numerical uncertainty. Among these, trajectory $A$ stands out immediately: it contains the resonances $f_n$ responsible for the pronounced peaks in the total cross-section shown in Fig.~4 in the Main Text. At large $s$, this trajectory is well-described by the asymptotic form $\ell \sim \sqrt{s} \log s$, which is consistent with an amplitude with Froissart growth $\sigma_\text{tot}(s) \sim \log^2 s$.

The rightmost trajectories---labeled $B$, $C$, and $D$---converge more slowly. Some of the faint ``dips" in the cross-section plot, denoted $g_n$, can be attributed to resonances on  trajectory $B$.\footnote{A similar phenomenon was recently observed in $\pi\pi$ scattering~\cite{Guerrieri:2024jkn}.}

As shown in the upper-right panel of Fig.~\ref{fig:chew_frautschi}, we find that trajectories $B$, $C$, and $D$ intersect the $\Re m^2 = 0$ axis. According to Regge theory \cite{Collins:1977jy}, the highest intercept $\alpha_0$ governs the high-energy behavior of the forward scattering amplitude, $T(s, 0) \sim s^{\alpha_0}$, and consequently, the total cross-section $\sigma_{\text{tot}}(s) \sim s^{\alpha_0 - 1}$. A rising cross-section thus requires $\alpha_0 \geq 1$, with the corresponding trajectory traditionally referred to as the \emph{Pomeron} in QCD~\cite{Chew:1962eu,Gribov:1968uy}.

From our Chew-Frautschi plot, the  Pomeron could be associated with trajectory $B$ as it is well-fitted by a linear trajectory\footnote{From here on we will identify $\Re m^2$ with $t$ when talking about resonances as usually done in Regge theory.} $\alpha(t)=\alpha_0+\alpha^\prime t$, with $\alpha_0\simeq 1.1$, and $\alpha^\prime\simeq 0.2$. It is curious that these values are numerically close to the experimental values extracted from hadronic collisions \cite{Covolan:1996uy, Luna:2003kw}.\footnote{Coincidentally, they are also close to the values extracted in \cite{Acanfora:2023axz}.} An independent fit of the growth of our amplitude yields a similar value for $\alpha_0 \simeq 1.2$ (see below).\footnote{Note that compliance with the Froissart bound strictly requires $\alpha_0 \leq 1$, and similarly to experimental fits in  proton-proton scattering, the values extracted for $\alpha_0$ are only believed to hold for a transient energy range.}

We also identify several unconventional trajectories, labeled \( A' \), \( Z_1 \), \( Z_2 \), and \( Z_3 \).\footnote{Similar trajectories were first observed in the context of supergravity amplitudes~\cite{Guerrieri:2022sod} and further investigated in~\cite{Guerrieri:2023qbg}.} Among these, the \( A' \) trajectory is particularly notable for exhibiting a turning point, as shown in the bottom-right inset. Trajectories with similar behavior in the forward limit—specifically those of the square-root form \( \alpha(t) = 1 + r_0 \sqrt{t} \)— were first proposed by J. Schwarz \cite{Schwarz:1968zz} and have subsequently appeared in few other instances within the classical Regge theory literature~\cite{Sawada,OEHME1970573,Gribov:1969ig,Bronzan:1971cyt,Bronzan:1972wd} (see also Sec.~8.3 of~\cite{Collins:1977jy}), particularly in connection with the saturation of the Froissart bound~\cite{Oehme:1971omw,Oehme:1973ch,Pakvasa:1974av,Dubovikov:1976ub, Kupsch:1982aa,Kupsch:2008hq}.

To probe the asymptotic growth of the Froissart amplitude directly, we study the effective exponent
\be
\alpha_0^\text{eff}(s) = s \, \frac{d}{ds} \log \overline{|T(s,0)|},
\ee
where \( \overline{|T(s,0)|} \) denotes a smeared version of the amplitude over a circular arc in the complex plane~\cite{Gumus:2023xbs}:
\bea
\overline{|T(s,0)|} &=& \frac{1}{2\pi i} \int_{|v-2|=s} \frac{|T(v,0)|}{v-2} \, dv \nn\\
&=& \frac{1}{2\pi} \int_0^{2\pi} d\theta \, |T({2+}s e^{i\theta}, 0)|.
\eea

\begin{figure}[h!]
    \centering    \includegraphics[width=\linewidth]{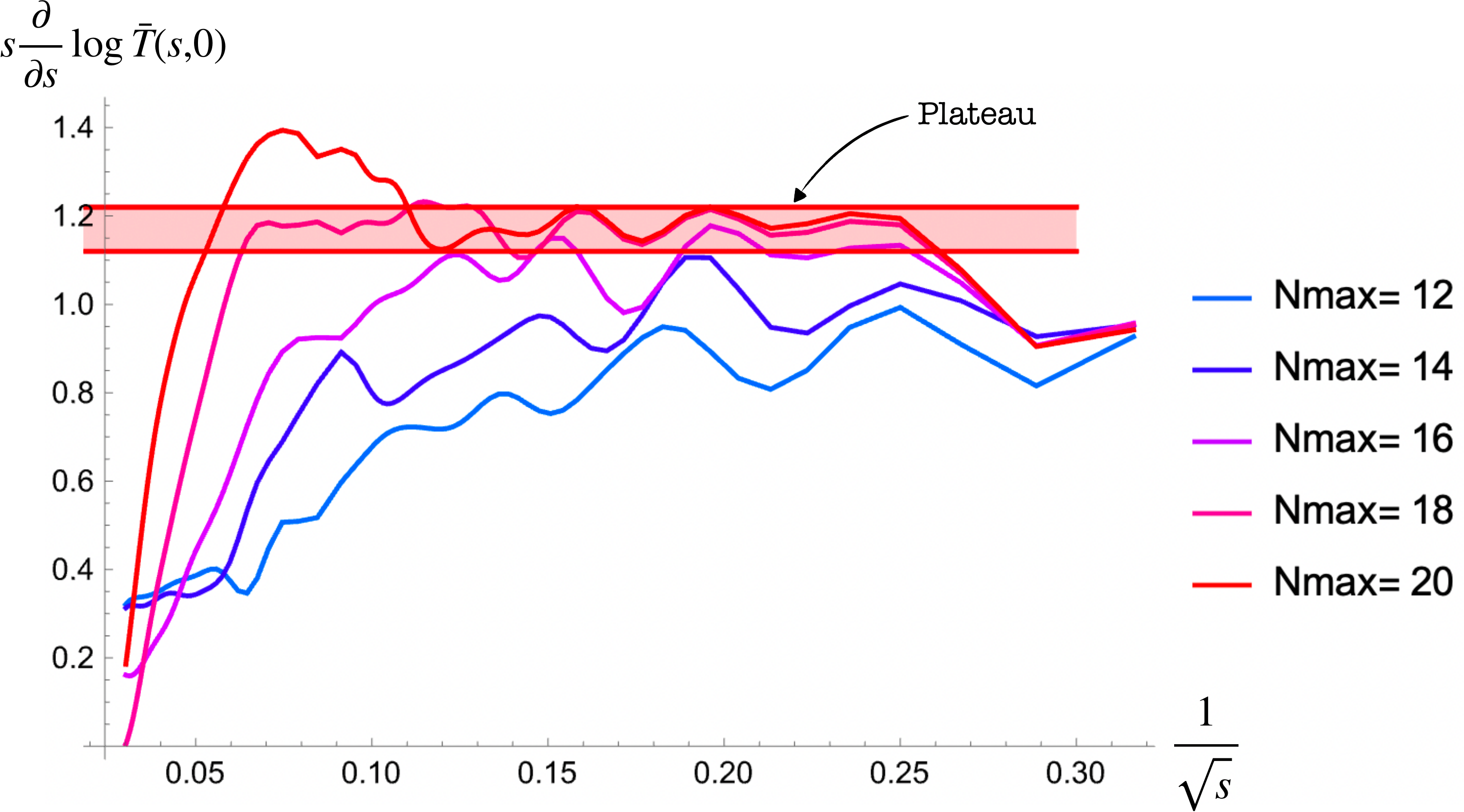}
    \caption{Effective growth exponent \( \alpha_0^\text{eff}(s) \) as a function of \( 1/\sqrt{s} \), computed from a smearing of the amplitude along an arc of radius \( s \) in the complex plane. Different curves correspond to increasing values of \( N_{\text{max}} \). A plateau develops for large enough \( N_{\text{max}} \), indicating approximate Regge behavior at finite energy.}
    \label{fig:effective_growth}
\end{figure}

Figure~\ref{fig:effective_growth} shows the behavior of \( \alpha_0^\text{eff}(s) \) as a function of \( 1/\sqrt{s} \) for various values of \( N_{\text{max}} \). A notable feature is the emergence of a plateau at intermediate energies for large \( N_{\text{max}} \), indicating that the amplitude mimics power-law growth over a finite energy range.

This plateau, however, is transient. The ansatz used in Eq.~(16) of the Main Text asymptotically tends to a constant as \( s \to \infty \) at fixed \( t \), so \( \alpha_0^\text{eff}(s) \to 0 \) in this limit. Nonetheless, as \( N_{\text{max}} \) increases, the region over which the plateau persists also extends to higher energies.

We interpret this behavior as an effective Reggeization of the amplitude at finite \( N_{\text{max}} \): in the limit \( N_{\text{max}} \to \infty \), one would expect the plateau to extend indefinitely. For \( N_{\text{max}} = 20 \), we estimate the height of the plateau to lie within the range \( 1.12 < \alpha_0^\text{eff} < 1.22 \), in good agreement with the expected pomeron intercept \( \alpha_0 \approx 1.15 \) see in the Chew-Frautschi plot in Figure \ref{fig:chew_frautschi}. This growth should eventually unitarize to Froissart-like behavior $\sim s \log^2 s$.

\end{document}